\documentclass{aa}
\usepackage[utf8]{inputenc}
\usepackage[varg]{txfonts}
\usepackage[breaklinks, colorlinks, citecolor=blue, linkcolor=blue]{hyperref}
\usepackage[usenames, dvipsnames]{color}
\usepackage{amsmath}
\usepackage{graphicx}
\graphicspath{{./fig/}}
\usepackage[english]{babel}
\usepackage{gensymb}
\usepackage{siunitx}
\usepackage{float}
\usepackage{xurl}
\usepackage{longtable}
\usepackage{fancyhdr}
\usepackage{natbib}
\bibpunct{(}{)}{;}{a}{}{,} 
\usepackage{enumitem}
\usepackage[normalem]{ulem}
\usepackage[version=4]{mhchem}
\usepackage{overpic}
\usepackage{orcidlink}
\usepackage{subcaption} 
\makeatletter

\def\instrefs#1{{\def\scsep{\def\scsep{,}}\@for\w:=#1\do{\scsep\ref{inst:\w}}}}

\renewcommand{\inst}[1]{\unskip$^{\instrefs{#1}}$}

\let\orgautoref\autoref
\renewcommand{\autoref}
        {\def\equationautorefname{Eq.}
         \def\figureautorefname{Fig.}
         \def\sectionautorefname{Sect.}
         \def\subsectionautorefname{Sect.}
         \def\subsubsectionautorefname{Sect.}
         \orgautoref}

\renewcommand*\aa@pageof{, page \thepage{} of \pageref*{LastPage}}

\makeatother
\let\linenumbers\relax
\let\runninglinenumbers\relax

\title{Interpretable Gaussian process periodogram for identifying and differentiating periodic and quasi-periodic signals in time series}

\subtitle{An application to stellar radial velocity measurements}

\titlerunning{Gaussian Process Periodogram}

\author{M.\,Daspute \inst{ari,ice} \orcidlink{0009-0006-2517-3065}
\and L.\,Tal-Or \inst{ari,ags} \orcidlink{0000-0003-3757-1440}
\and M.\,Perger \inst{ice,ieec} \orcidlink{0000-0001-7098-0372}
\and P.\,Chaturvedi \inst{tifr} \orcidlink{0000-0002-1887-1192}
\and I.\,Ribas \inst{ice,ieec} \orcidlink{0000-0002-6689-0312}
\and K. R.\,Sreenivas \inst{sydn} \orcidlink{0000-0003-1179-2069}
\and A. Reiners \inst{IAG} \orcidlink{0000-0003-1242-5922} 
}

\institute{
\label{inst:ari}Department of Physics, Ariel University, Ariel 40700, Israel \\
\email{daspute.mangesh@gmail.com, levtalor@ariel.ac.il}
\and
\label{inst:ags}Astrophysics, Geophysics, and Space Science Research Center, Ariel University, Ariel 40700, Israel
\and
\label{inst:ice}Institut de Ciències de l’Espai (ICE, CSIC), Campus UAB, Carrer de Can Magrans s/n, 08193 Bellaterra, Spain
\and
\label{inst:ieec}Institut d'Estudis Espacials de Catalunya (IEEC), 08860 Castelldefels (Barcelona), Spain
\and
\label{inst:tifr}Department of Astronomy and Astrophysics, Tata Institute of Fundamental Research, Mumbai, India
\and
\label{inst:sydn}
Sydney Institute for Astronomy, School of Physics, University of Sydney, Sydney, NSW 2006, Australia
\and
\label{inst:IAG}
Institut für Astrophysik, Georg-August-Universität, Friedrich-Hund-Platz 1, D-37077 Göttingen, Germany
}

\abstract{
\textit{Context.} Stellar activity creates quasi-periodic radial velocity (RV) signals that can mimic planets and cause false positives. Identifying the stellar rotation period is therefore essential, yet it is unknown for many stars.

\textit{Aims.} We aim to develop a tool to identify quasi-periodic signals, such as rotationally modulated activity signals, which change phase and amplitude over time and may show power at a harmonic of the rotation period.

\textit{Methods.} We developed a Gaussian process (GP) periodogram with a damped simple harmonic oscillator (dSHO) kernel and compared it with the generalized Lomb-Scargle (GLS) periodogram. 
We applied the GP periodogram to simulated planetary RV signals and StarSim-simulated RVs for different spot-region configurations, both with injected signal-to-noise ratios (S/N) ranging from 0.35 to 5.6. We also tested it on RV data of GJ 880, a star with a known rotational period and no known planets.

\textit{Results.} For complex spot configurations (TWO-asymmetric and Random), the GP periodogram reaches a given detection fraction at an S/N about four times lower than GLS, in our simulations. It can identify and differentiate periodic and quasi-periodic signals, such as Keplerian signals and stellar activity, using the lifetimes and amplitudes of the GP kernel terms. On GJ 880, the GP periodogram achieves a detection fraction of 0.95 for stellar rotation periods using 38\% fewer observations than the GLS periodogram.  

\textit{Conclusions.} The GP periodogram is a new open-source tool that complements GLS for detecting rotationally modulated activity signals, especially in sparse, noisy data.
}

\nolinenumbers            
\begin{document}
\nolinenumbers

\maketitle 

\section{Introduction}\label{sec:intro}

A quasi-periodic phenomenon is one whose time evolution is not strictly periodic. Over time, it exhibits amplitude or phase changes, while the underlying period remains constant. In stellar radial velocity (RV) measurements, a common example is rotationally modulated activity from starspots \citep{Saar_1997ApJ_quasi_periodic_star_theory, Queloz2001_CCF}.

The exoplanetary signal is periodic, and the stellar activity signal is quasi-periodic in nature \citep{Haywood2014_quasi_periodic, Nava_2020_quasi_periodic, Hara2023_quasi_periodicity}. 
State-of-the-art spectrographs like CARMENES \citep{Quirrenbach2018carmenes}, NEID \citep{schwab2016neid}, EXPRES \citep{Jurgenson2016expres}, ESPRESSO \citep{Pepe2021espresso}, HARPS \citep{mayor2003harps} and MAROON-X \citep{Seifahrt2018maroonx} have achieved long-term stability below 1 m\,s$^{-1}$. 
An Earth-mass exoplanet in the habitable zone produces a semi-amplitude of $\sim1$\,m\,s$^{-1}$ around M-dwarfs and $\sim10$\,cm\,s$^{-1}$ around Solar-type stars in the radial velocity time series \citep{Vanderburg2016_activity_floor_ms, Fischer_2016_rv_amplitude_hz}. 
About 57\% of the M dwarfs analyzed by \citet{lafarga2021} show a periodic activity-related signal, and planets are common, with on average one or more planets per star \citep{Cassan2012_planets} and $1.44\pm0.20$ planets per M dwarf \citep{Ribas2023_planet_occurance_activity_RV}.
The rotationally modulated stellar activity signal, whose major contribution comes from star spots, may mimic the planetary signal, appearing in a periodogram as a peak in a period range similar to that of exoplanets, leading to many false positives \citep{Robertson2014_false_positive, Rajpaul2015_false_positive, Dumusque2017_data_challenge_rv_floor_fap}. 



In Sun-like stars and even exceptionally quiet solar analogs such as $\tau$ $Ceti$, stellar magnetic activity routinely induces radial velocity variations of 0.5--2 m\,s$^{-1}$ that obstruct the detection of low-mass planets \citep{Haywood2016_solar_activity, Feng_2017_tau_ceti_activity}. For M dwarfs, it produces radial velocity scatter of 1--3 m\,s$^{-1}$, which remains a dominant source of correlated noise in high-precision RV measurements \citep{lafarga2021, Bonfils_2013_activity_floor}. Overall, the noise produced by stellar activity has led to a floor of $\sim1$\,m\,s$^{-1}$ for the semi-amplitude of the discovered exoplanets since 2010, even though instrument development continued to enable the detection of signals smaller than that \citep{Dumusque2011activity_floor, Anna2023stellar_activity, Dumusque2018_lines, Dumusque2017_data_challenge_rv_floor_fap, Zhao_2022_data_challenge}.


In some cases, a planetary signal with an RV semi-amplitude smaller than the correlated noise level can be detected and correctly modeled. A prerequisite is precise knowledge of the rotational period, which is commonly obtained by calculating either the Generalized Lomb-Scargle periodogram \citep[GLS,][]{Zechmeister2009GLS} or the autocorrelation function \citep[ACF,][]{McQuillan2013_harmonic} of either photometry or activity-index time series \citep[e.g.,][]{Newton2016_rotational_period_habitability}. For example, \citet{shan2024rotational_periods} identified the rotational periods of $\sim75\%$ of the CARMENES-survey M-dwarf stars using SuperWASP and TESS photometry and spectroscopic activity indicators. 
\citet{Breton2025roatational_period} cross-matched Gaia and K2 data to detect the periods of 744 stars out of 1063 analyzed.
  
The GLS periodogram \citep{lomb1976gls, scargle1982gls, Zechmeister2009GLS} fits a sine function to the data at each trial frequency. It is similar to a Fast Fourier Transform (FFT), but it works for unevenly sampled data. It is ideal for detecting nearly circular-orbiting planets, which produce RV data in the form of a sine wave. Eccentric orbits show additional peaks at half the period and higher harmonics, although very high eccentricities may suppress these harmonics \citep{Baluev2015_keplerian_periodogram}. Since activity can change phase and amplitude, GLS usually shows a lower peak power for activity signals, compared to Keplerian signals of similar amplitude. Often it shows more power in the second harmonic of the true rotational period. Therefore, for noisy, limited data, it is difficult to reliably identify the rotational period using a GLS periodogram of activity indicators or photometry. 

GLS-based extensions, such as BGLS \citep{Mortier2015BGLS} and SGLS \citep{Mortier2017SGLS}, aid exoplanet and stellar activity detection. The Phase Distance Correlation (PDC) periodogram quantifies the degree of phase dependence (in each trial period) without assuming any model \citep{Zucker2015_pdc1_subharmonic, Zucker2016_pdc2,zucker2017pdc, Binnenfeld2024}. But it is still tailored to detect a strictly periodic signal. USuRPER can detect periodic variability of the spectrum shape \citep{Binnenfeld2020USuRPER}, and Partial USuRPER and partial PDC periodograms can simultaneously detect shift and shape variations in spectra, corresponding to Keplerian and activity signals \citep{Binnenfeld2022_sparta_usurper}, albeit at a higher computational cost. Other frameworks search for multiple periodicities simultaneously, such as the $\ell_1$-periodogram \citep{Hara2017_l1_periodogram}, or use nonparametric kernel smoothing to track amplitude and phase modulations \citep{Suveges2018_kernel_smoothing}. A Keplerian periodogram fits Keplerian orbital parameters to RV data at each trial frequency \citep{Cumming2004_keplerian_periodogram, Baluev2015_keplerian_periodogram} but it runs slower and is restricted to Keplerian-shaped signals. To address signal coherence, apodized Keplerian periodograms incorporate Gaussian window functions to distinguish long-lived planetary signals from decaying stellar features based on their temporal lifetimes \citep{Gregory2016_apodised_keplerian}. 


A Gaussian process \citep[GP,][]{Rasmussen2006gp_book} is well-suited for identifying correlated signals over time, such as stellar activity. 
In astrophysics, GPs have been used to model stellar oscillations \citep{Brewer2009GP_astrosysmology}, active galactic nuclei \citep{Kelly2014GP_AGN}, logarithmic flux of X-ray binaries \citep{Uttley2005GP_xray_binary}, correlated instrumental noise \citep{Gibson2012gp_instrumental_systematics}, and transit light curve fitting \citep{ ForemanMackey_2017_gp}. GP kernels like damped simple harmonic oscillator (dSHO) and quasi-periodic cosine (QPC) \citep{Perger2021gp, Nicholson2022_QPC_simulation_read, Faria2022GP_qpc_proxima} are used to model the activity signal once it is identified using a GLS periodogram of photometry or activity indicators. Activity is modeled alongside Keplerian signals, and their relative likelihoods are compared to find the best model that explains the data \citep{Kossakowski2021_dSHO_TOI-1201, Kemmer2022_dSHO_GJ3929b, sanz-Forcada2025dsho_planet_gp, Kossakowski2023_dSHO_Wolf_1069_b, Mascareno2023_dSHO_GJ_1002_b_c, Gorrini2023_dSHO_GJ724_GJ3988, Mallorquin2024_dSHO_photometryTOI-1135b}. \citet{Angus2018_GP_rotational_periods} use a GP with a quasi-periodic (QP) kernel to infer rotation periods from $Kepler$ photometry, providing a posterior distribution for the period rather than a detection statistic. GP hypothesis tests were also used to address general aperiodic noise \citep{Gurpide_2025_gp_vs_gls}. However, no GP-based period-detection method, which provides a detection significance, calibrated against false alarm probability, was applied to stellar activity signals in RV data.


In this paper, we present a GP periodogram that tests whether a quasi-periodic signal is present in a time series, and apply it to detect rotationally modulated activity signals in RV data.
In Sect. \ref{sec:method}, we explain the construction of the GP periodogram. Section \ref{sec:simulation_data} describes the simulated datasets and the real data used for testing, and poses the question each simulation addresses. Then, Sects. \ref{subsec:fap} to \ref{subsec:real_data_gj880_main} address each of the posed questions, detailing the tailored simulations and results in their respective subsections. 
We demonstrate the open-source code accompanying this paper in Sect. \ref{sec:code}. We discuss our findings in Sect. \ref{sec:Discussion}, and conclude the results in Sect. \ref{sec:Conclusion}.


\section{GP framework and choice of kernel} \label{sec:method}

In standard regression, one optimizes the parameters of a model function to minimize the error in predicting the data. Gaussian process regression, on the other hand, is a flexible model for correlated, noisy data. Instead of (or in addition to) a model of each measurement's mean, a GP models the covariance matrix of the data with itself, assuming an empirically motivated functional form of the correlation \citep[the kernel function,][]{Vetterling1992_numerical_recipies}. The underdamped SHO kernel provides a flexible, empirically motivated covariance model for quasi-periodic signals with time-varying amplitude and phase. Its oscillator form is a mathematical analogy and does not imply a physical model of stellar activity. In our GP periodogram, we use a dSHO kernel to model activity-induced RVs \citep{ForemanMackey_2017_gp, Dreizler2025_dsho}. 
In a dSHO kernel, the two SHO terms are added together, and the period of the second oscillator, or the second SHO term, is fixed to half that of the first one. This choice is motivated by the observation that the activity signal often appears in both the first and second harmonics \citep{McQuillan2013_harmonic, Boisse2011_harmonic}. To have the same lifetime for both oscillators, the second quality factor ($Q$ in Eq. \eqref{GP_kernel}) is twice that of the first one. 

We construct the GP periodogram by calculating, for each trial frequency in the Nyquist window, the log-likelihood difference ($\Delta\ln L$) between the alternative model, which includes a GP kernel to describe the covariance matrix of the data, and a null model for the data. The null model ($H_0$) we use includes a constant zero point (or offset) and a normally distributed jitter term. Thus, the null hypothesis posits that no periodic or quasi-periodic signal is present, but it allows for an additional Gaussian noise term that keeps the covariance matrix diagonal (see Eq. \eqref{covmat}). The alternative model ($H_1$) in each trial frequency is a GP with a dSHO kernel at that frequency, plus a jitter term and a constant zero point. While $H_0$ is unique for each dataset, $H_1$ is evaluated on a uniform grid spanning the Nyquist window. The Nyquist window goes from $f_{\min} = 1/T$ d$^{-1}$ to $f_{\max} = 0.5$ d$^{-1}$ with a step size of $\delta f = 1/T$. $T$ is the timespan of observations, which for stellar RV measurements is typically given in days. The amplitudes ($S$) of each term/oscillator and the quality factor ($Q$) of the GP kernel, as well as the global offset and jitter terms, are free parameters, optimized to maximize $\Delta\ln L$ in each trial frequency. 
 In the limit of $Q>0.5$, the dSHO kernel approaches a function given by
\begin{equation}
\begin{split}
    k(\tau) \approx\, & S_0 \, \omega \, Q \exp\!\left( -\frac{ \omega \, \tau}{2 \, Q} \right) \cos(\omega \, \tau) \\
    & + 4 S_1 \, \omega \, Q \exp\!\left( -\frac{\omega \, \tau}{2 \, Q} \right) \cos(2 \, \omega \, \tau),
\end{split}
\label{GP_kernel}
\end{equation}
in which $\tau_{ij} \equiv |t_i - t_j|$ is the time difference between any two observations, $\omega = 2 \pi f$ is the angular frequency of the oscillator, and the subscripts 0 and 1 are for the first and second oscillators, respectively. For both $H_0$ and $H_1$, the covariance matrix can be written as:
\begin{equation}
    C_{ij}^{2} = (\sigma_i \sigma_j + s_\mathrm{INS}^{2}) \delta_{ij} + k(\tau_{ij}),
\label{covmat}
\end{equation}
where $s_\mathrm{INS}$ is the unknown jitter term and $\sigma_i$ are measurement uncertainties. Under $H_0$, $S_0$ and $S_1$ are fixed to zero, so $k(\tau_{ij})$ = 0 and the covariance matrix is diagonal. Under $H_1$, $k(\tau_{ij})$ is the dSHO kernel of Eq. \eqref{GP_kernel}, with $S_0$ and $S_1$ as free parameters. In practice, $H_0$ is calculated only once per dataset.

To construct the GP periodogram, we make the standard assumption that the data only contain independent and identically (normally) distributed (iid-normal) measurements, so that the likelihood function of our data satisfies
\begin{equation}
    \ln L = -\frac{N_\mathrm{obs}}{2}\ln(2\pi) - \frac{1}{2}\ln|C| - \frac{1}{2}\sum_{i=1}^{N_\mathrm{obs}}\sum_{j=1}^{N_\mathrm{obs}} r_i r_j C_{ij}^{-1}.
\end{equation}
Here, $r_{i/j} = v_{i/j,\rm obs} - v_{\rm mean}$ is the measurement residual at observation $i/j$, calculated from $v_{i/j,\rm obs}$, the observed RV of the star at time $t_{i/j}$, and $v_{\rm mean}$, the offset RV. $N_\mathrm{obs}$ is the total number of measurements and $|C|$ is the determinant of $C_{ij}$.


Once optimized, the kernel function's hyperparameters can be related to real physical quantities of the system. The amplitude of the power spectral density of each oscillator ($S$) has units of $\text{m}^2 \text{s}^{-2} \text{d}$ \citep{Quirrenbach2022_gp_amplitude}. They can be related to the RV amplitude ($A$) via
\begin{equation}
    A = \sqrt{2 S \omega Q} = \sqrt{\frac{4 \pi S Q} {P}}, 
\label{amplitude}
\end{equation}
where $\omega = 2 \pi/P$ is the angular frequency of the oscillator. The quality factor $Q$ of the oscillator is related to the lifetime ($\gamma$) via
\begin{equation}
    \gamma = \frac{Q P}{\pi} = \frac{2 Q}{\omega}.
\label{lifetime}
\end{equation}
This lifetime represents the time required for the signal to decay by a factor $e$. For fast rotators, active region patterns remain stable across multiple rotations and they are expected to have the shortest-lived spots, establishing a minimum lifetime threshold of 10 days \citep{Giles2017_lifetime, Namekata_2019_lifetime, Santos2021_lifetime, Basri2022_lifetime}. For this reason, we bound $Q \ge 0.5$ for periods $P > 20\pi$ days and enforce a minimum lifetime $\gamma \ge 10$ days for $P \le 20\pi$ days, ensuring a continuous transition across parameter regimes throughout the periodogram. 
The optimal quality factors, or common lifetime of the oscillators, are sensitive to the correct frequency and can lead to a wrong inference about the nature of the signal if the frequency grid is undersampled. Therefore, it is advisable to always oversample the frequency grid by a factor of 10 relative to the periodogram's resolution.   

The free parameters are optimized to maximize $\Delta\ln L$ in each trial frequency by using the L-BFGS-B optimization algorithm \citep{Byrd1995_LBFGSB}. Since the hyperparameter optimization problem is nonlinear, the optimizer can get stuck in local minima, leading to suboptimal results. To overcome this problem, a grid search over the GP hyperparameters is performed for each trial frequency to obtain a good starting guess for the optimization before computing the periodogram. The grid comprises seven points equally spaced in $\ln S_0$ and $\ln S_1$, ranging from $-10$ to $10$; five points equally spaced in $\ln Q$, ranging from $1$ to $\ln (10 T)$, and five points equally spaced in $\ln (s_\mathrm{INS})$, ranging from $\ln (\rm RMS/100)$ to $\ln (\rm RMS)$.

The main reason for choosing the dSHO over other kernels is that, in addition to its fast implementation in \textit{Celerite} \citep{ForemanMackey_2017_gp}, it was empirically found to be a good description of the covariance matrix of RV residuals, after removing orbital signals \citep{Perger2021gp, Nicholson2022_QPC_simulation_read}. We propose that the dSHO kernel performs well in modeling activity signals, while remaining flexible enough to also model planetary signals and to allow us to distinguish them by inspecting the optimized parameters.




\section{Simulations and data}
\label{sec:simulation_data}


We aim to evaluate the new tool's performance on data with known ground truth. The performance metric is $\Delta\ln L$. 
We simulated Keplerian orbits with the \textit{RadVel} package \citep{Fulton2018_radvel} to generate planet-only radial velocity time series. We used \textit{StarSim} version 1.3.0.1 to generate synthetic radial velocity data of stellar activity induced by star spots and rotation \citep{Herrero2016_starsim, Rosich2020_starsim_application}. We did not simulate flares, which are short-lived transients \citep{Pettersen1989ARO_flares, Davenport2014_flare_duration}, or differential rotation, which broadens or splits the rotation peak \citep{Reinhold2013_differential_rotation}, in order to isolate the rotational modulation. \textit{StarSim} is capable of simulating different configurations of star spots and faculae and provides time series of RV, activity indicators, filling factors, and photometry. It has been used to simulate data for developing new models to mitigate the stellar activity problem \citep{Perger2021gp, Perger2023ML, Baroch2020_starsim_application, Rosich2020_starsim_application}.

All simulated datasets (Sects. \ref {subsec:fap}--\ref{subsec:Monte-Carlo_simulation_main}) span 1000 days. Each measurement has an uncertainty of 1\,m\,s$^{-1}$ and a jitter of 1\,m\,s$^{-1}$, which together give Gaussian white noise of $\sqrt{2}$\,m\,s$^{-1}$. The injected signal amplitudes, sampling timestamps, and periods differ between simulations, as stated in each section. We define the signal-to-noise ratio (S/N) as the RMS of the injected signal divided by the white-noise level of $\sqrt{2}$\,m\,s$^{-1}$.



The following sections, addressing one question at a time, present both the signals generated and the analysis results:
\begin{itemize}
    
    \item Section 4 (False Alarm Probability and $\Delta\ln L$): How does $\Delta\ln L$ calibrate against the false alarm probability (FAP) for the GP and GLS periodograms? We use noise-only data to determine $\Delta\ln L$ thresholds at FAP levels of 10\%, 1\%, and 0.1\%. We also test whether the GP periodogram overfits sinusoidal signals relative to GLS.

    \item Section 5 (Sinusoidal/Keplerian): How does the GP periodogram behave with a sinusoidal signal, equivalent to a circular Keplerian orbit, under irregular sampling? 
    
    \item Section 6 (Uniform Sampling): How does aliasing from daily gaps appear in the GP periodogram? 
    
    
    \item Section 7 (Monte Carlo Simulations): How does the GP detection performance compare with GLS for stellar activity with ONE, TWO, TWO-asymmetric, and Random spot configurations, as well as for circular and eccentric Keplerian orbits, as a function of signal RMS? To address this question, we study the following cases:
    \begin{enumerate}
        \item ONE: Activity with spots on one active region.
        \item TWO: Activity with spots on two symmetric active regions.
        \item TWO-asymmetric: Activity with spots on two asymmetric active regions.
        \item Random: Activity with spots on the entire surface of the star.
        \item Circular Planet: Keplerian orbit with zero eccentricity.
        \item Eccentric Planet: Keplerian orbit with eccentricity (e) = 0.8 and argument of periastron = $\pi/2$.
    \end{enumerate}
    \item Section 8 (Real RV data: GJ~880): Does the GP periodogram recover a known rotation period from fewer observations than GLS? We test this by downsampling CARMENES RVs of GJ 880.
\end{itemize} 



\section{False alarm probability and $\Delta\ln L$} \label{subsec:fap}

\subsection{Simulation details} \label{subsec:fap_simulation}
At present, there is no analytical formulation for FAP calculations for the GP periodogram. An accurate way to evaluate FAP values for a given dataset is to perform a large number (at least $1000$) of either Monte Carlo (for known noise properties) or bootstrap (for unknown noise properties) simulations. However, for a large dataset with hundreds or thousands of data points and a high-resolution periodogram, this may be time-consuming. Here, we therefore establish an empirical relation between $\Delta \ln L$ and FAP for the common case in RV exoplanet searches, which typically include an order of a hundred observations spanning several years. For this purpose, we simulated noise-only data with no injected signal. Characterizing the behavior of the GP periodogram when no underlying periodicity or quasi-periodicity is present is critical for preventing false detections and validating the empirical FAP thresholds. 

We performed 10\,000 Monte Carlo (MC) simulations with such noise-only data to determine the 10\%, 1\%, and 0.1\% FAP levels for both GP and GLS periodograms. Observation times $t_i$ are sampled random uniformly from $\mathcal{U}(0, 1000)$\,d, and radial velocities are drawn from a Gaussian distribution $\mathcal{N}(0, \sigma^2)$ with $\sigma = \sqrt{2}\text{ m s}^{-1}$ and an observational uncertainty of $1\text{ m s}^{-1}$. The frequency search extended up to 0.5 d$^{-1}$ on a grid ten times finer than the formal periodogram resolution. To evaluate the dependence on sample size, this procedure was repeated for $N$ = 10, 30, 100, 300, 1000 observations.

To complement the noise-only FAP thresholds, we establish an empirical relation between the GP and GLS peak $\Delta\ln L$ values using signal-injection simulations, and test whether the higher number of degrees of freedom of the GP causes overfitting. We simulated 100 datasets with an injected sinusoidal signal at a fixed period of 40 days. Each dataset comprised 100 irregularly sampled observations over the 1000-day baseline, with signal semi-amplitudes ranging from 0.0005 m\,s$^{-1}$ to 8 m\,s$^{-1}$. 

\subsection{Results} \label{subsec:fap_simulation_results}

\begin{figure}
    \centering
    \includegraphics[width=1\linewidth]{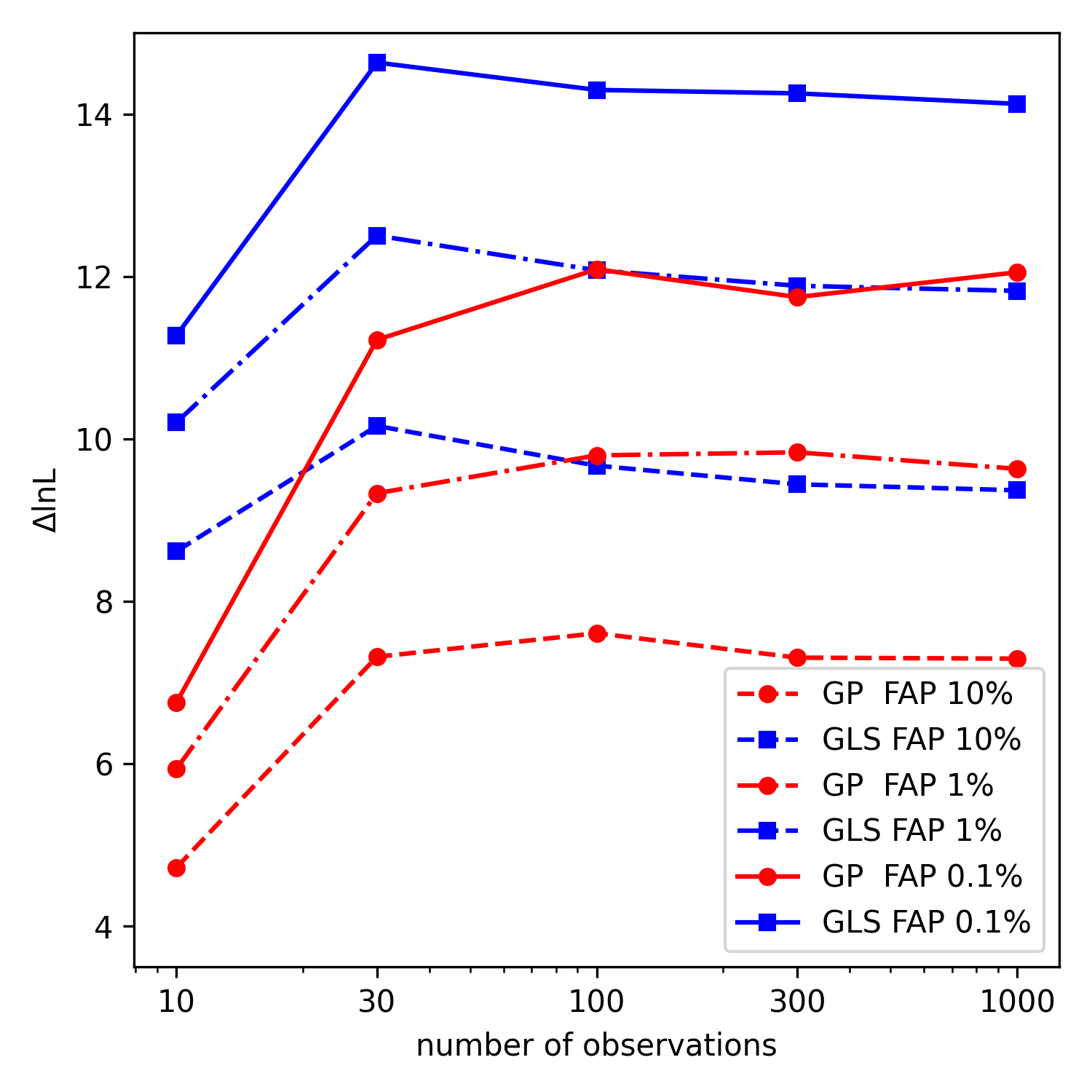}
    \caption{Empirical $\Delta\ln L$ detection thresholds, corresponding to FAP levels of 0.1\% (solid line), 1\% (dash-dot), and 10\% (dash) for GP (red) and GLS (blue) periodograms vs number of observations ($N$).}
\label{fig:gp_gls_FAP}
\end{figure}

Figure \ref{fig:gp_gls_FAP} depicts the empirical relation between $\Delta\ln L$ and FAP levels of 0.1\%, 1\% and 10\% for both GP and GLS periodogram across sample sizes $N \in \{10, 30, 100, 300, 1000\}$. For $N>30$, the FAP thresholds reach a plateau and remain stable. Across all evaluated FAP levels, the required $\Delta\ln L$ threshold for GP is systematically lower than that of the GLS periodogram by approximately 2, similar to the spacing between the 0.1\%, 1\%, and 10\% FAP levels. This indicates that, at the same $\Delta\ln L$, a GP-periodogram detection has an order of magnitude higher statistical significance than a GLS periodogram. We stress that a lower $\Delta\ln L$ threshold for the GP periodogram does not, by itself, demonstrate higher sensitivity to real signals. On a fixed frequency grid, GP models generally do not fit pure white noise as well as sinusoidal models do, so a smaller $\Delta\ln L$ already suffices to reject the null hypothesis in the absence of any true periodicity. At $N = 10$, both methods exhibit a pronounced decrease in the  $\Delta\ln L$ thresholds across all FAP levels.  

\begin{figure}
    \centering
    \includegraphics[width=1\linewidth]{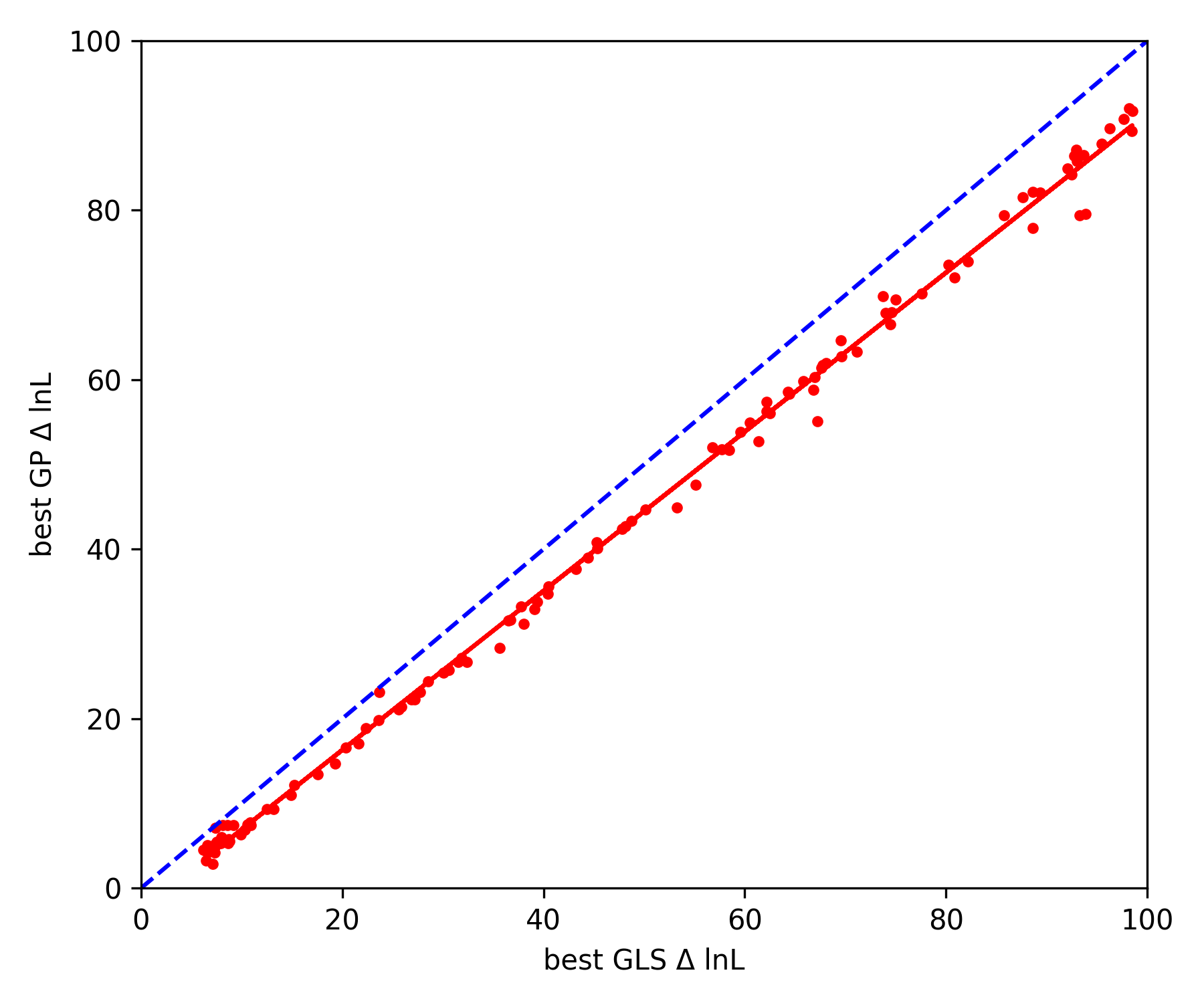}
    \caption{Peak $\Delta \ln L$ values of the GP vs GLS periodograms for the 100 simulations of a sinusoidal signal of period 40 days and different S/N values. The blue dashed line represents the unity relation, the red dots represent the data, and the red line represents a linear fit to the data with an offset of $-2.5$ and slope of 0.94.}
\label{fig:gp_vs_gls_dlnL}
\end{figure}

Figure \ref{fig:gp_vs_gls_dlnL} shows the peak $\Delta\ln L$ values of the GP vs GLS periodograms for the 100 simulations. Despite the different number of degrees of freedom in the GP and GLS periodogram model functions, the resulting peak $\Delta \ln L$ values are not markedly different. Although the GP periodogram yields a slightly lower peak $\Delta \ln L$, there is a clear relation between them, fitted to a line in Fig. \ref{fig:gp_vs_gls_dlnL} with an offset of $-2.5$ and slope of 0.94. 
Regardless of the reason for the small deviations from the identity relation, which we do not yet know, the close relation is sufficient for the $\Delta\ln L$ value to serve as a proxy for FAP, for $N>30$ and $\Delta\ln L < 100$. Compared with the GLS periodogram, in which $\Delta\ln L\sim15$ typically indicates a FAP\,$<0.001$, in the GP periodogram $\Delta\ln L\sim15$ may indicate an order of magnitude lower FAP. For easier comparison, we nonetheless use $\Delta\ln L=15$ as the fiducial FAP\,=\,0.001 threshold for both periodograms throughout the rest of the paper.


\section{Sinusoidal/Keplerian} \label{subsec:sinusoidal_keplerian_main}

\subsection{Simulation details} \label{subsec:sinusoidal_keplerian}
We start with the simplest case of sinusoidal data with a period of 10 days (frequency of 0.1 d$^{-1}$) and a semi-amplitude of 1 m\,s$^{-1}$. It also represents a Keplerian signal with zero eccentricity. There is no activity signal. We sampled 300 timestamps from a uniform random distribution spanning 1000 days. In this first simulation, we ignore the effects of periodic sampling and data windowing, which we address later. This is the simplest case of the injected signal intended to introduce the GP periodogram and show its features. 

\subsection{Results} \label{subsec:sinusoidal_Results}

\begin{figure*}
    \centering
    \includegraphics[width=0.48\textwidth]{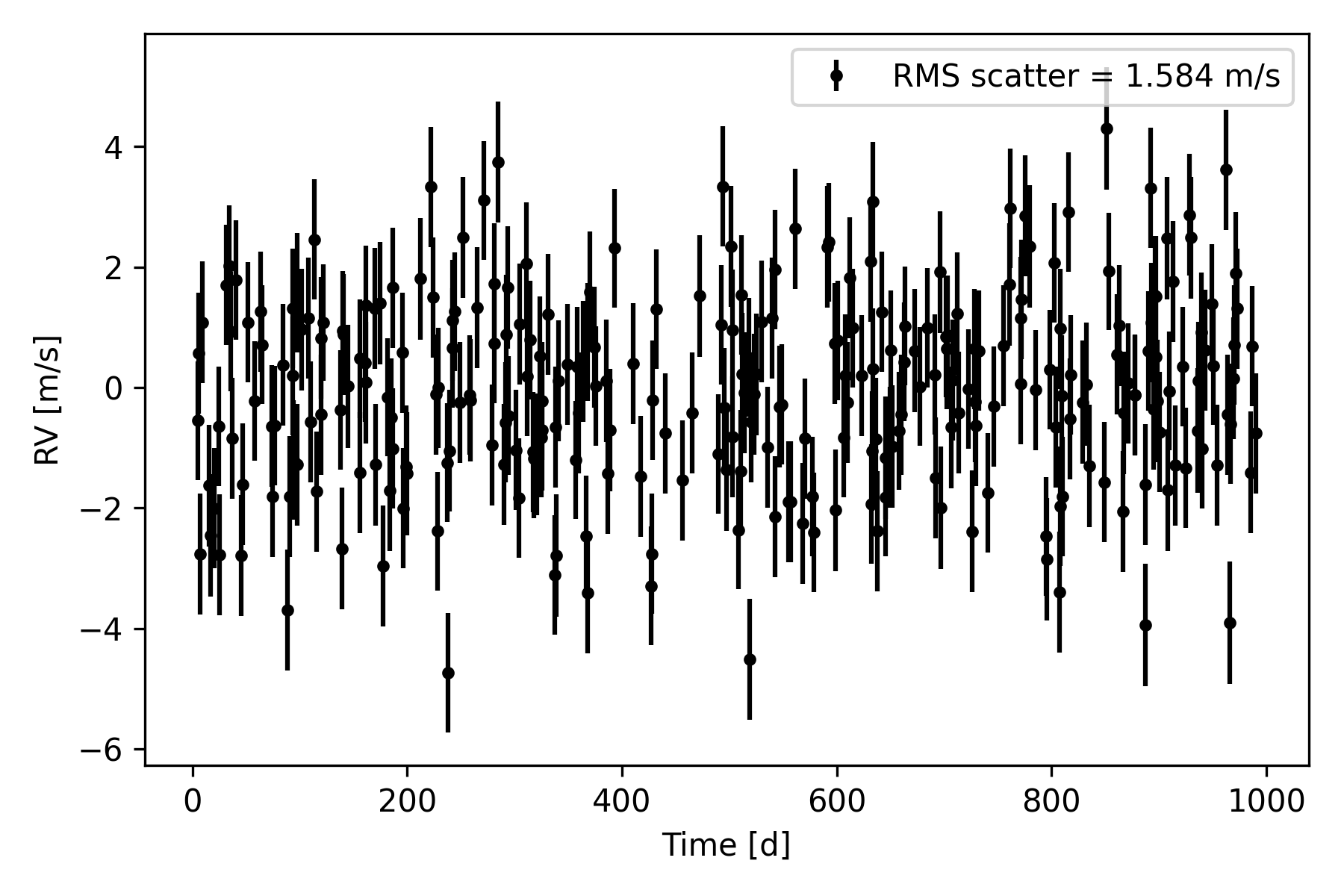} 
    \includegraphics[width=0.48\textwidth]{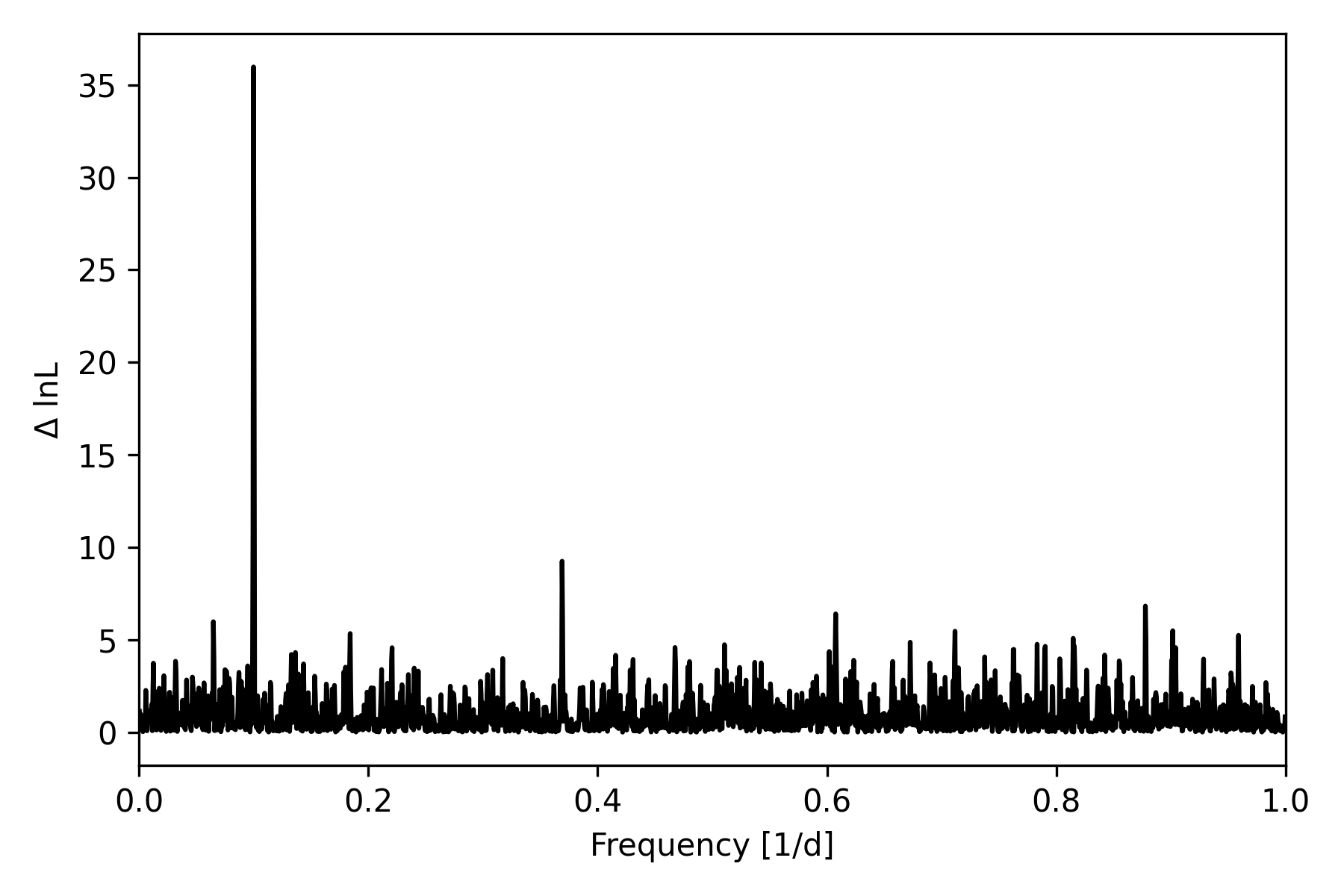} 
    \\
    \includegraphics[width=0.48\textwidth]{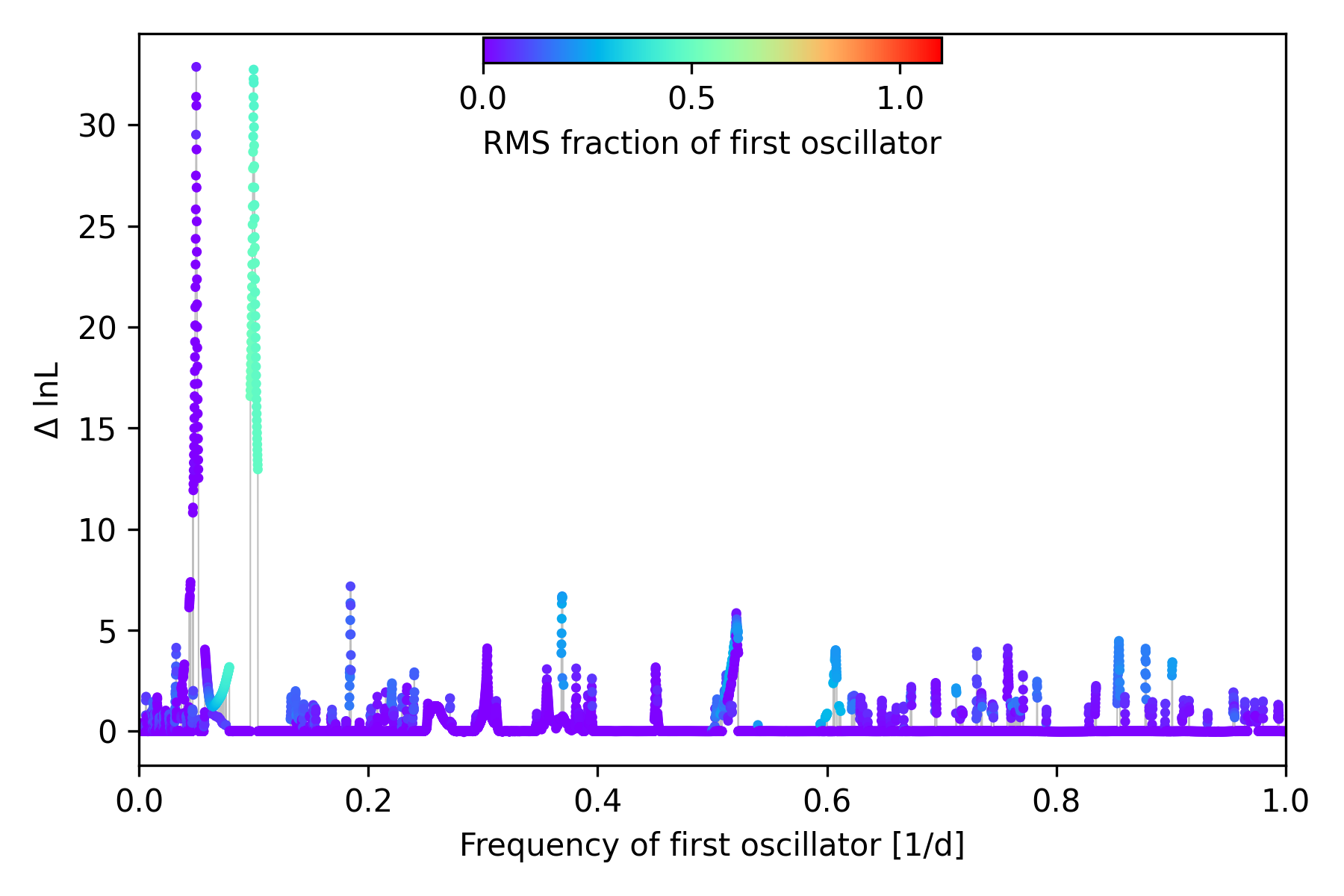}
    \includegraphics[width=0.48\textwidth]{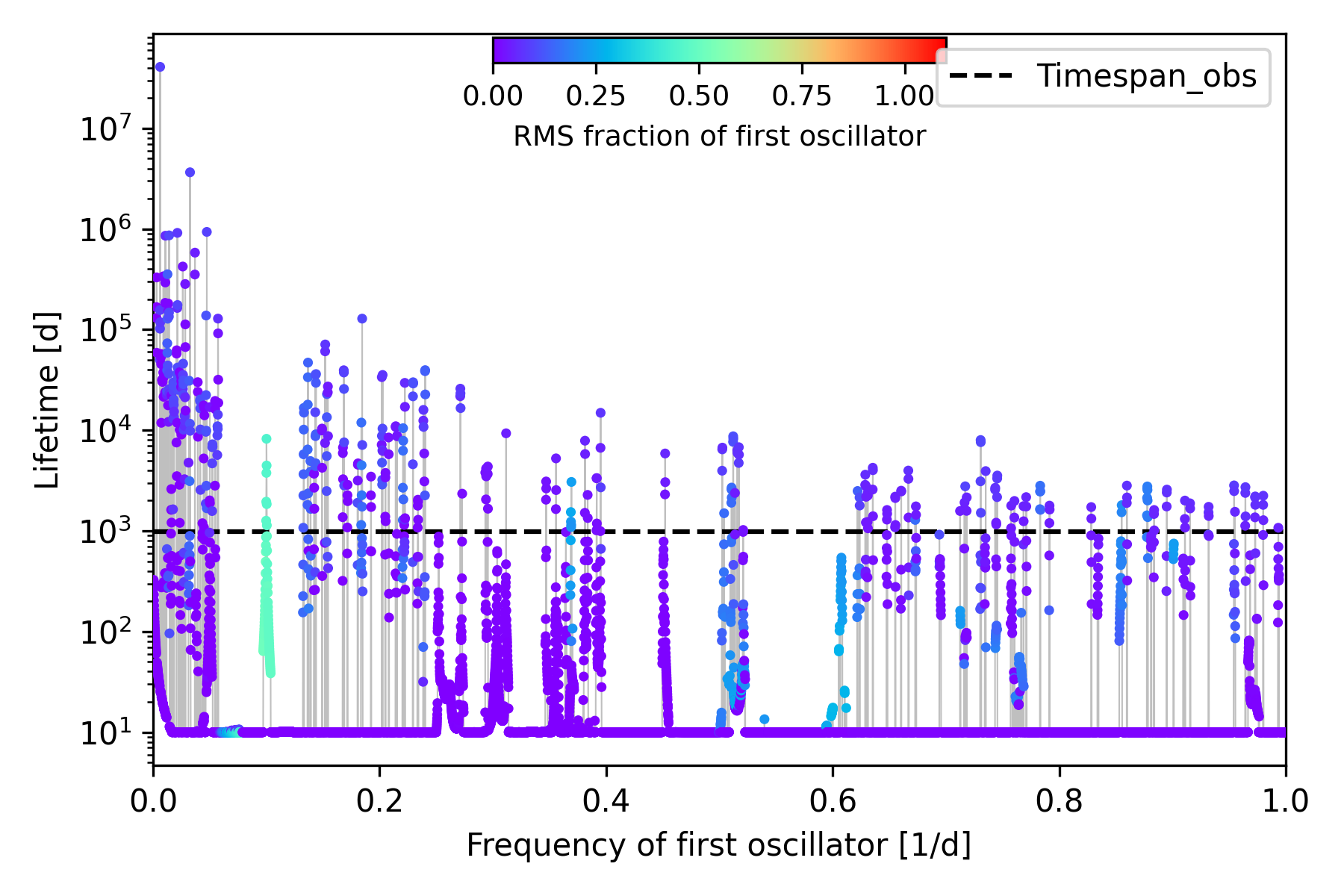}
     \caption{Periodogram analysis of a sinusoidal signal with true frequency of 0.1 d$^{-1}$. The first panel shows the time series of RV with uniformly randomly sampled sinusoidal data. The second plot shows the GLS periodogram with $\Delta\ln L$ normalization on the y-axis. A clear signal is observed at 0.1 d$^{-1}$. The third plot shows a dSHO kernel based GP periodogram of the same data, with peaks at 0.1 d$^{-1}$ and 0.05 d$^{-1}$. The color coding is based on the RMS of the first oscillator relative to the data, with red for the highest. A thin gray line connects the evaluated frequencies. The fourth plot shows the common lifetime of the signals modeled by the first and second oscillators, with color coding the same as in the GP periodogram. The black horizontal dashed line indicates the timespan of the observation, which in this case is 1000 days.} 
       
     \label{fig:uniform_random_sinusoidal_planet}
\end{figure*}

To illustrate the visual appearance of the GP periodogram when a signal is present, Figure \ref{fig:uniform_random_sinusoidal_planet} shows periodogram results for a sinusoidal or planetary signal in data sampled at random times. The GP periodogram is plotted against the frequency of the first oscillator. Because the second oscillator of the dSHO kernel is fixed at twice that frequency, probing a trial frequency of 0.1\,d$^{-1}$ means that the first oscillator models the data at 0.1\,d$^{-1}$ and the second oscillator models the data at 0.2\,d$^{-1}$.
The color coding in the GP periodogram is based on the RMS of the first oscillator of the dSHO GP kernel relative to the RMS of the data, so that the highest RMS fraction is shown in red color and the lowest RMS fraction of 0 is shown in purple color. The maximum RMS fraction was set to 1.1 to accommodate rare cases in which the model RMS exceeds the data RMS. The radial velocity amplitude (A) of the 0.1 d$^{-1}$ signal is 1.087 m\,s$^{-1}$ in the first oscillator (at 0.1 d$^{-1}$) and only 0.16 m\,s$^{-1}$ in the second oscillator (at 0.2 d$^{-1}$). This indicates that the first oscillator models half of the RMS of the data, giving the GP periodogram a green color at 0.1 d$^{-1}$ in Fig.\,\ref{fig:uniform_random_sinusoidal_planet}. At the correct frequency, the GP recovered the correct radial velocity amplitude of the injected signal despite the added noise and data uncertainty. 

Another important property of the GP periodogram is the lifetime of the oscillators.
The lifetime graph at the bottom of Fig. \ref{fig:uniform_random_sinusoidal_planet} shows the lifetime of the signal at the corresponding frequency. It is the common lifetime of the two oscillators, color-coded by the RMS fraction of the first oscillator similar to the GP periodogram plot. 

At the correct frequency of 0.1 d$^{-1}$, the best fit quality factors for the first and second oscillators are 2588 and 5176, respectively, indicating that the first and the second oscillators require $2588/\pi$ and $5176/\pi$ cycles to decay the signal by a factor of $e$ or to change phase. The common lifetime of the signal in the oscillators is 8238 days. It shows that the signal is very stable over the observation period. 

The dSHO GP kernel acts as a two-prong fork or detector. The first points to the period we are probing, and the second to half of it. The detector reading is the sum of the two prongs. While capturing a planetary signal with zero eccentricity, or a sinusoidal signal, it models the sinusoidal with one of the oscillators, giving it high amplitude (or RMS fraction) and common lifetime, and suppresses the other oscillator by keeping its amplitude (and thus the RMS fraction) close to zero.   

There is also a second peak with a similar $\Delta\ln L$ at 0.05 d$^{-1}$, corresponding to half the frequency of the injected signal. It is a feature of the GP periodogram with a dSHO kernel: at this trial frequency, the first oscillator is at 0.05\,d$^{-1}$ and the second is at 0.1\,d$^{-1}$, the frequency of the injected signal. The second oscillator therefore models the data as well as the first oscillator does at the correct frequency, giving a similar $\Delta\ln L$. However, in this case, the second oscillator captures more RMS than the first. The low RMS fraction of the first oscillator in this case is emphasized by the purple color of the 0.05 d$^{-1}$ peak in the GP periodogram. At 0.05 d$^{-1}$, the best-fit RV amplitude of the first oscillator is 0.06 m\,s$^{-1}$, and that of the second one is 1.04 m\,s$^{-1}$, while the common lifetime of the oscillators is 17\,000 days. 

The existence of this second peak might seem like a nuisance, potentially pointing toward false signals at half the true frequency. This is why the RMS fraction explained by each oscillator and its best-fit lifetime are important complementary pieces of information. Given the RV amplitudes (or RMS fractions), one concludes that 
the 0.05 d$^{-1}$ peak is an artifact (a duplicate), not a real signal, despite its high $\Delta\ln L$. Importantly, its characteristics allow us to confirm the coherent nature of the signal at 0.1 d$^{-1}$. 


Unlike in the GLS periodogram, prominent peaks in the GP periodogram exhibit base broadening. This is especially true for peaks with high $\Delta\ln L$ irrespective of their nature. Around such peaks, the $\Delta\ln L$ of the GP periodogram is not zero even for frequencies at which the $\Delta\ln L$ of the GLS periodogram has decayed into the noise. 
In some cases, the broadened base of the peak extends to a nonzero floor in $\Delta\ln L$ for a wider frequency range. This increase in width at the bottom of the prominent peak and the nonzero floor arise because the data contain a correlated signal, whether of planetary origin or stellar activity. So, for any frequency, and especially for a frequency close to an existing signal, a GP with a short lifetime will fit the nearby correlated noise better than a sinusoid of the same frequency. This is due to the flexibility of the GP model. 
This is prominent in data with high RMS that contain either activity or Keplerian signals. However, compared with the GLS periodogram, this nonzero floor does not elevate the peak $\Delta\ln L$ for any signal. It merely prevents us from seeing signals with $\Delta\ln L$ below the floor at that frequency.  

There is also a floor for the lifetime graph. It comes from our choice of a minimum lifetime of 10 days. For the planetary signal mentioned above, there is a peak in the lifetime at a frequency corresponding to the planet's correct orbital frequency and half of it. The other peaks in the lifetime graph with low $\Delta\ln L$ and a purple color correspond to models with small-amplitude oscillations that are long-lived but do not explain the spread in the data. 

\section{Uniform sampling} \label{subsec:Uniform_cadence_simulation_main}

\subsection{Simulation details} \label{subsec:Uniform_cadence_simulation}
It is common to have daily gaps in astronomical data obtained from ground-based telescopes. These gaps place an upper limit on the frequency that can be informative from the data, called the Nyquist frequency. To clearly show the aliases of the daily window function in the GP periodogram, we sampled data every midnight from a sinusoidal signal with a semi-amplitude of 1 m\,s$^{-1}$ and a frequency of 0.1 d$^{-1}$.


\subsection{Results} \label{Uniform_cadence_results}

\begin{figure}
\includegraphics[width=1\linewidth]{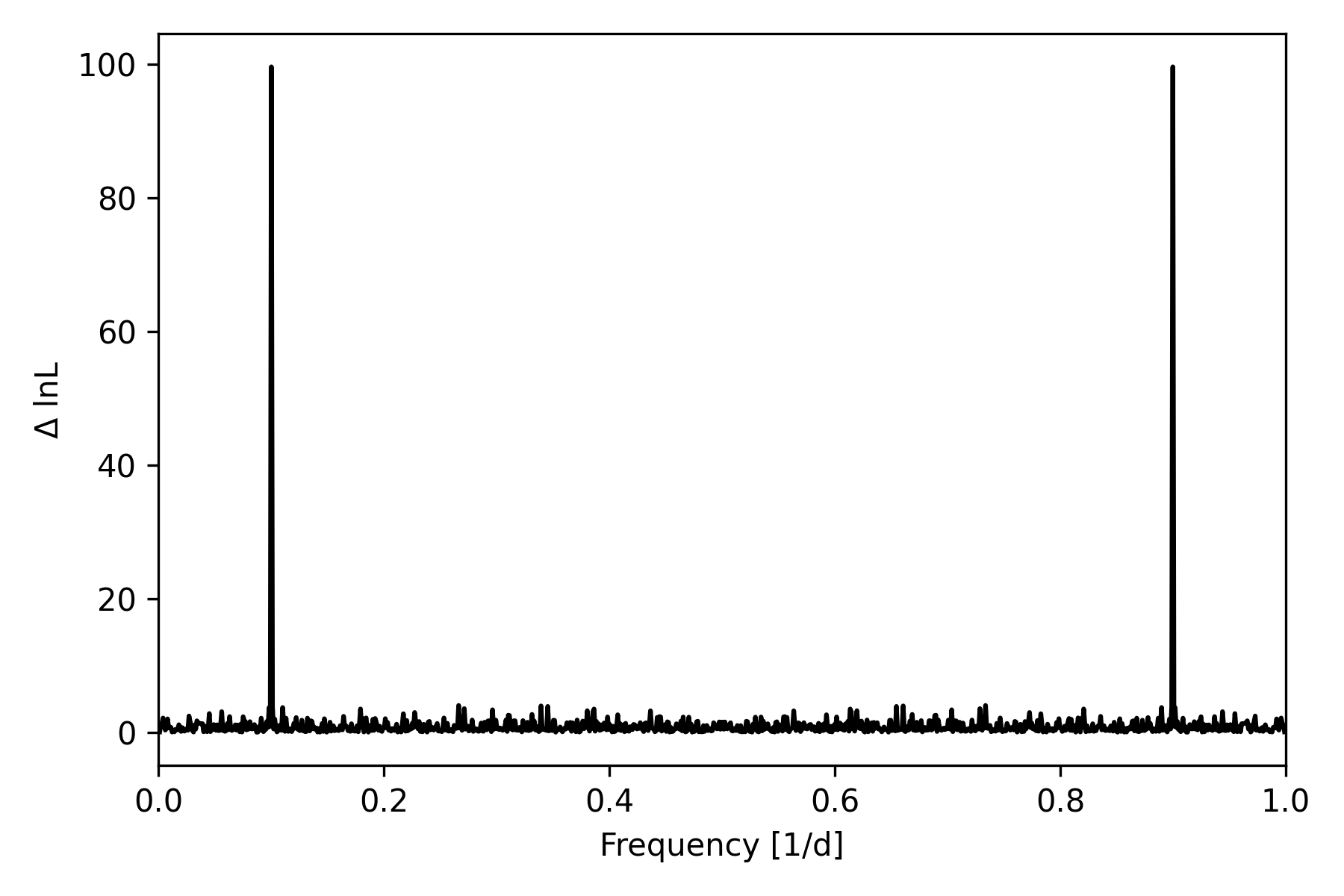} 
\\
\includegraphics[width=1\linewidth]{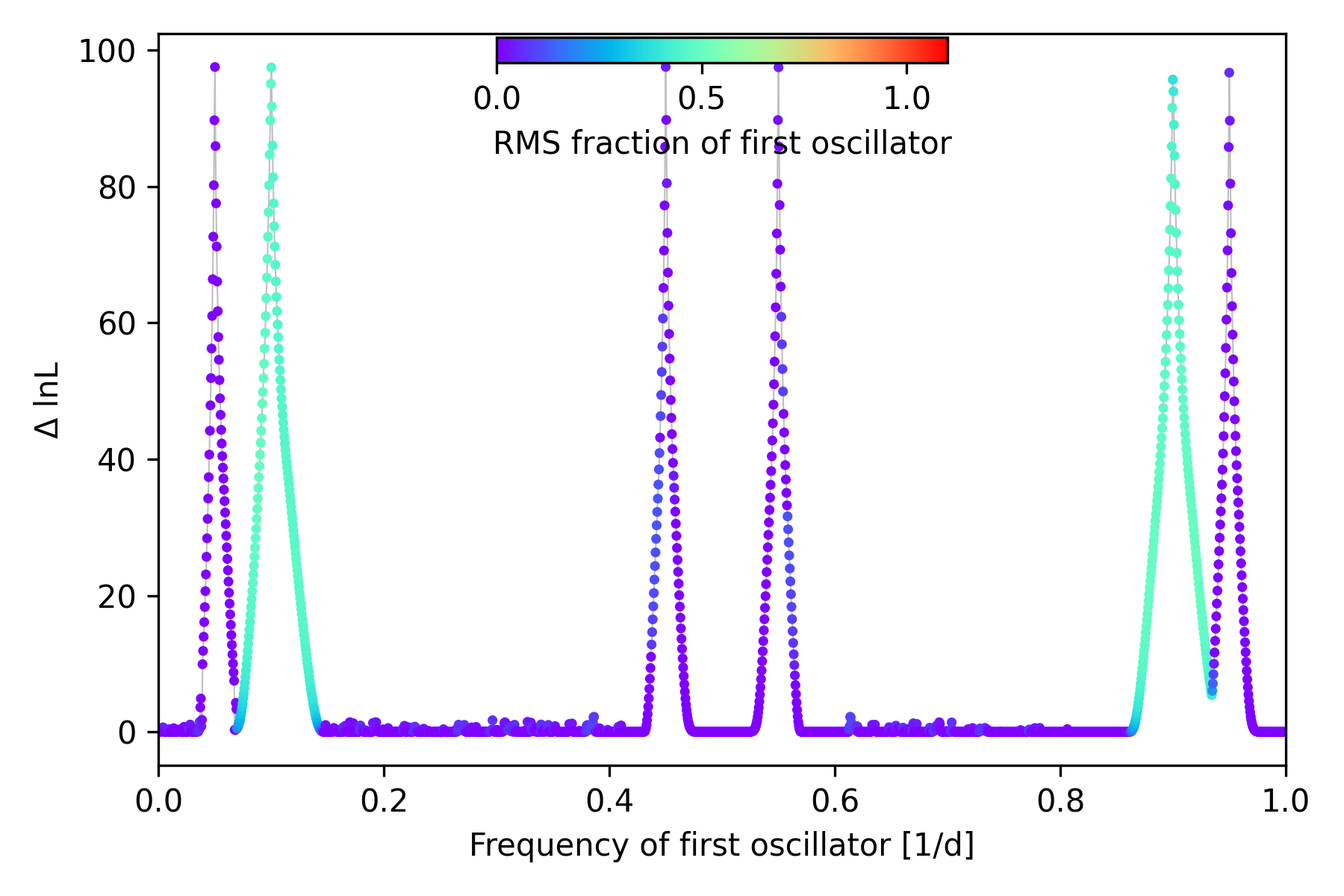}
\\
\includegraphics[width=1\linewidth]{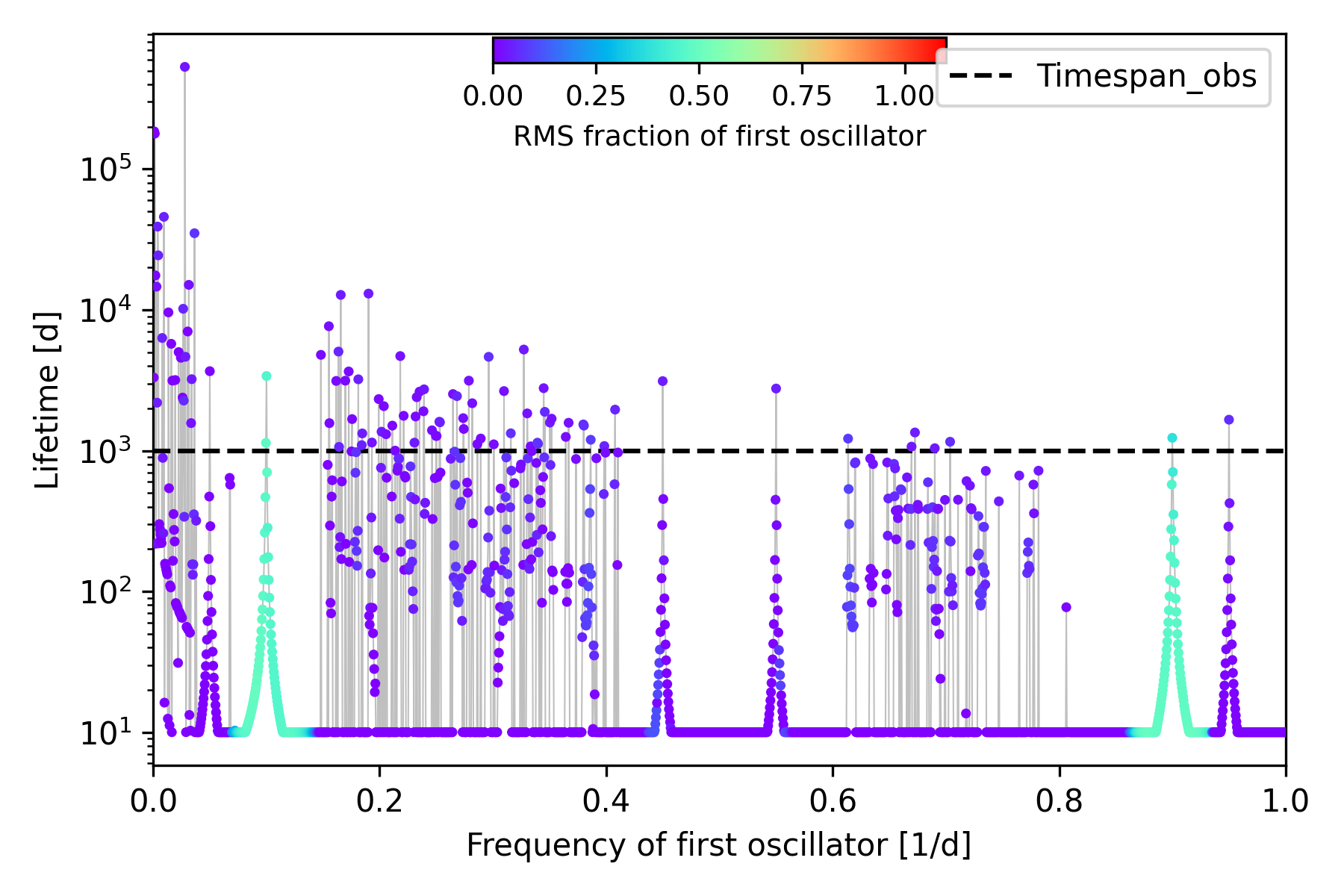}
\caption{The top plot shows the GLS periodogram of the daily midnight-sampled RV time series containing a Keplerian signal at 0.1 d$^{-1}$ with zero eccentricity. It has clear signals at 0.1 and 0.9 d$^{-1}$. The plots in the middle and bottom show the GP periodogram and the lifetime of the same data.}  
\label{fig:uniform_midnight_sinusoidal}
\end{figure}

Figure \ref{fig:uniform_midnight_sinusoidal} shows GLS and GP periodograms for a time series of a sinusoidal signal from Sect.\,\ref{subsec:Uniform_cadence_simulation}, sampled uniformly once per day. 
Both periodograms show a strong signal at 0.1 and 0.9 d$^{-1}$, as expected from the mirroring of the graph around the Nyquist frequency. The GP periodogram captures these signals with the first oscillator but shows additional strong peaks at 0.05, 0.45, 0.55, and 0.95 d$^{-1}$. At a frequency of 0.05 d$^{-1}$, the first oscillator is at 0.05 d$^{-1}$, and the second oscillator is at twice that frequency. Hence, like in Fig. \ref{fig:uniform_random_sinusoidal_planet}, that peak appears in a purple color. The signal at 0.95 d$^{-1}$ is a mirror reflection of the signal at 0.05 d$^{-1}$ around the Nyquist frequency. The purple color of the peaks at 0.45 and 0.55 d$^{-1}$ indicates that they, too, reflect a signal at twice those frequencies. In strictly uniform sampling, there is also an expected peak at 1.1 d$^{-1}$ in both GLS and GP periodogram. So, when the second oscillator captures the signals at 0.9 and 1.1 d$^{-1}$, we get peaks at half those frequencies, at 0.45 and 0.55 d$^{-1}$. Similarly, the lifetime graph shows peaks at the same frequencies as the GP periodogram (0.05, 0.1, 0.45, 0.55, 0.9, and 0.95 d$^{-1}$). 

\section{Monte Carlo simulations} \label{subsec:Monte-Carlo_simulation_main}

\subsection{Simulation details} \label{subsec:Monte-Carlo_simulation}
To study situations closer to real data, with noise, limited observations, and the presence of quasi-periodicity, we simulated different configurations of stellar activity spot regions and Keplerian signals, and compared results from GP and GLS periodograms to assess the advantages and limitations of the GP periodogram relative to GLS. 
To ease comparison across models, we kept the rotation period at 40 d because it is typical of cooler, slow-rotating stars, such as early M dwarfs, whose rotation periods are difficult to detect \citep{shan2024rotational_periods}. We used a spot lifetime of $200$ days, which is a typical value \citep{Basri2022_lifetime}, and maximum spot sizes between 2$^\circ$ and 3$^\circ$. Spots appear at uniform random times within the observation timespan, and the size of each spot grows from zero to its maximum size, then shrinks to zero again in a quadratic fashion over 200 days. Consequently, the spot lifetime and the observational baseline are 5 and 25 times the stellar rotation period, respectively, and the limited spot lifetime leads to small variations in the RV amplitude over the timespan of observation. The spot lifetime of 200 days is an input of the StarSim simulations and differs from the oscillator lifetime $\gamma$ (Eq. \eqref{lifetime}), which the GP periodogram estimates from the data. The inclination of the test star was set to $90^\circ$ (i.e., equator on). In the planetary simulations, the orbital period was fixed at 40 days. For the eccentric planetary case, the eccentricity was set to 0.8, and the argument of periastron was set to $\pi/2$. For each type of simulation, we sampled 100 new timestamps at random, similar in number to a typical RV planet-search campaign, but without the daily or seasonal gaps of real observing schedules. 

We considered four separate spot configurations to model stellar activity, namely: ONE, TWO, TWO-asymmetric, and Random. In the ONE spot configuration, there is a single active region at the equator. It spans latitudes from $-40^\circ$ to $+40^\circ$ and longitudes from $150^\circ$ to $210^\circ$. A total of 50 spots appear, evolve, and disappear in this region at random locations. The TWO spot configuration has two active regions of equal area, located near the star's equator on opposite sides, where spots appear. Active regions are located at latitudes $-40^\circ$ to $+40^\circ$ and longitudes $60^\circ$ to $120^\circ$ and $240^\circ$ to $300^\circ$. A total of 80 spots were simulated over the observation timespan. 
The TWO-asymmetric spot configuration comprises two active regions of different sizes, located near the equator and diagonally opposite on the star. The active latitude is always between $-40^\circ$ and $+40^\circ$. Active longitudes are $50^\circ$--$110^\circ$ and $250^\circ$--$270^\circ$ for the first 400 days, and $140^\circ$--$200^\circ$ and $340^\circ$--$360^\circ$ after 500 days of observation. This configuration deliberately induces a phase shift to evaluate the performance of the GP periodogram relative to the GLS, rather than to model physically realistic spot evolution. Finally, the Random spot configuration consists of 120 spots distributed randomly across the star's surface. A Polar spot configuration is also observed in stars \citep{Jeffers2007_polar, Hebrard2016polar}, but it is omitted because it behaves similarly to a random spot configuration with latitude limited to the polar region \citep{Perger2021gp}. It is also observed in fast-rotating stars for which it is easy to find the rotational period \citep{Schuessler1992_polar_rapid}.  

We simulated activity and planetary signals of seven different RMS values: 0.5, $1/\sqrt{2}$, 1, $\sqrt{2}$, 2, 4, and 8 m\,s$^{-1}$. The observational uncertainty was set to 1 m\,s$^{-1}$, and Gaussian noise of $\sqrt{2}$\,m\,s$^{-1}$ was added as mentioned in Sect. \ref{sec:simulation_data}, motivated by the typical CARMENES uncertainty of 1.5\,m\,s$^{-1}$ \citep{Ribas2023_planet_occurance_activity_RV}. 
Given these values, the injected S/N ranges from 0.35 to 5.6. 


Our successful detection criteria for the activity signal are that there should be a peak above $\Delta\ln L$ of 15 and within two resolution elements of the true frequency, or its second harmonic, where the resolution element is the inverse of the observation timespan. The detection fraction is simply the fraction of times we successfully detected the signal. $\Delta\ln L$ of 15 corresponds to a FAP of less than 0.1\% for the GLS periodogram, which is generally required to claim detection in the exoplanet research. We ran 100 MC simulations at each point in the grid of spot configurations and RMS values to determine the fraction of times the GLS and the GP periodograms correctly and significantly detected the signal with the above-mentioned criteria, and recorded the detection fractions. 

\subsection{Results} \label{subsec:monte-carlo_results}



\begin{figure*}
\includegraphics[width=1\linewidth]{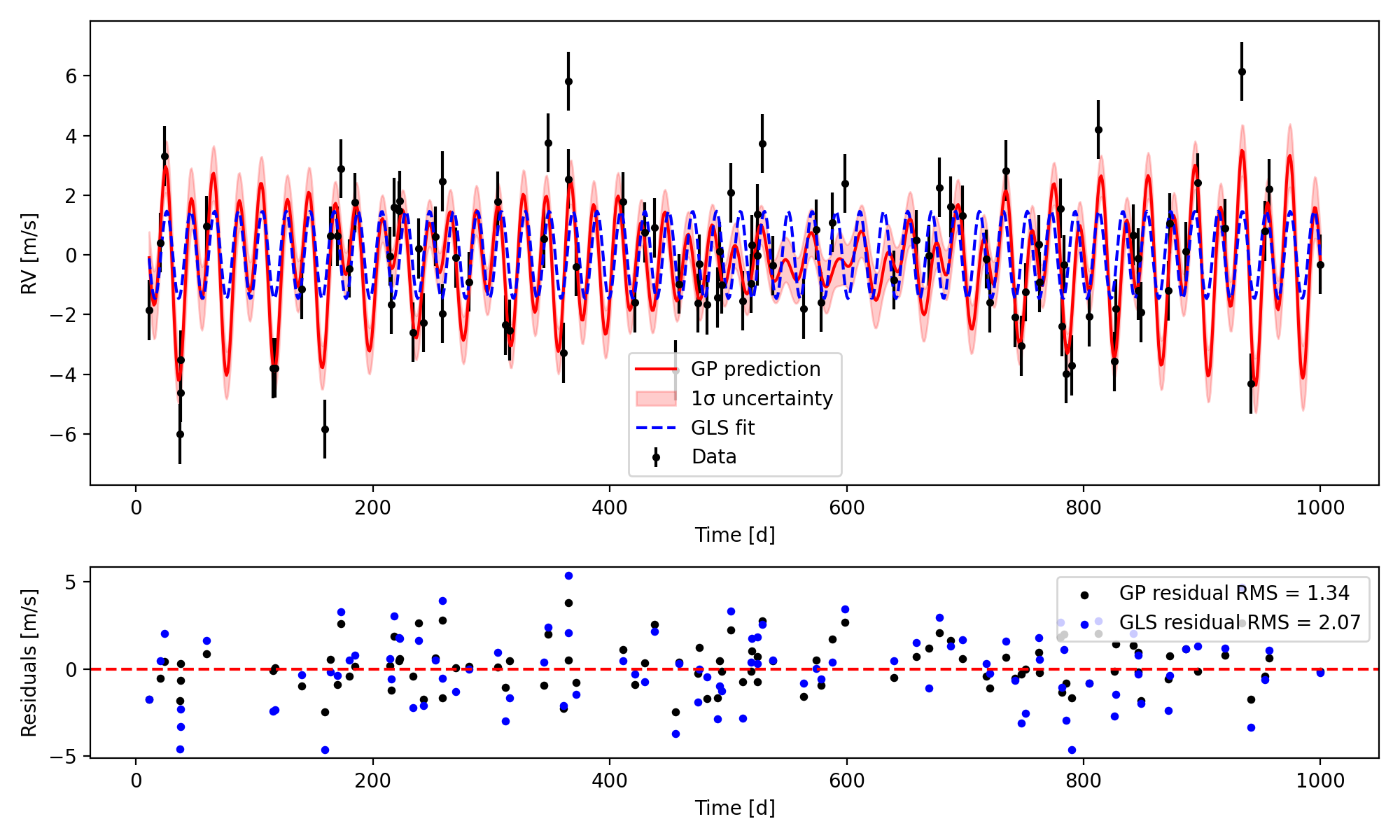}
\caption{GP vs GLS fits to simulated RV data of the TWO-asymmetric spot configuration with a rotational period of 40 days. Upper panel: simulated RVs with their uncertainties (black points), the GP prediction (red line) with its $1\sigma$ uncertainty (red band), and the GLS best-fit sinusoid (blue dashed line). Lower panel: residuals of the GP (black) and GLS (blue) fits.}  
\label{fig:activity_signal_GP_GLS_fit}
\end{figure*}
\begin{figure}
\includegraphics[width=1\linewidth]{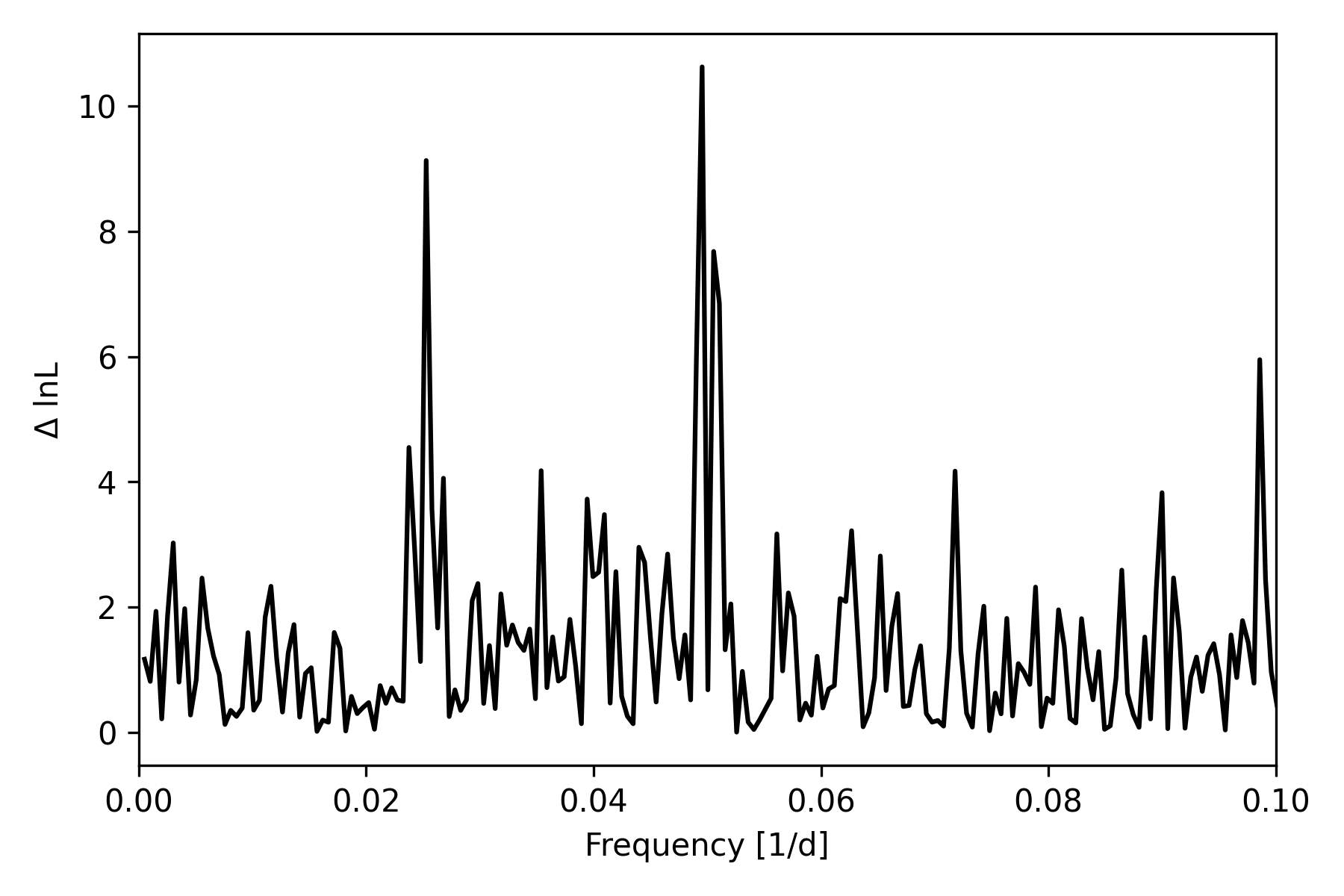}
\\
\includegraphics[width=1\linewidth]{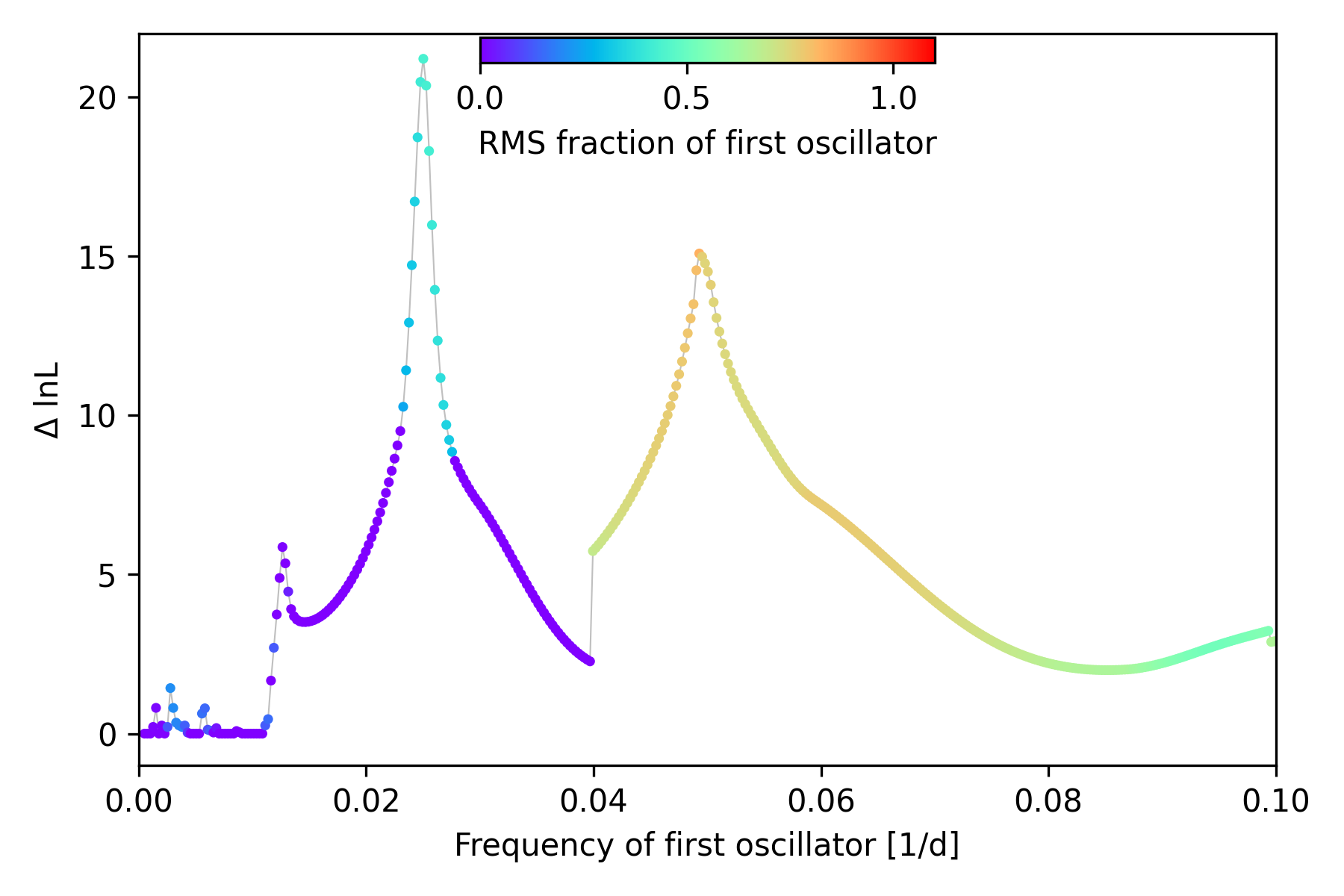}
\\
\includegraphics[width=1\linewidth]{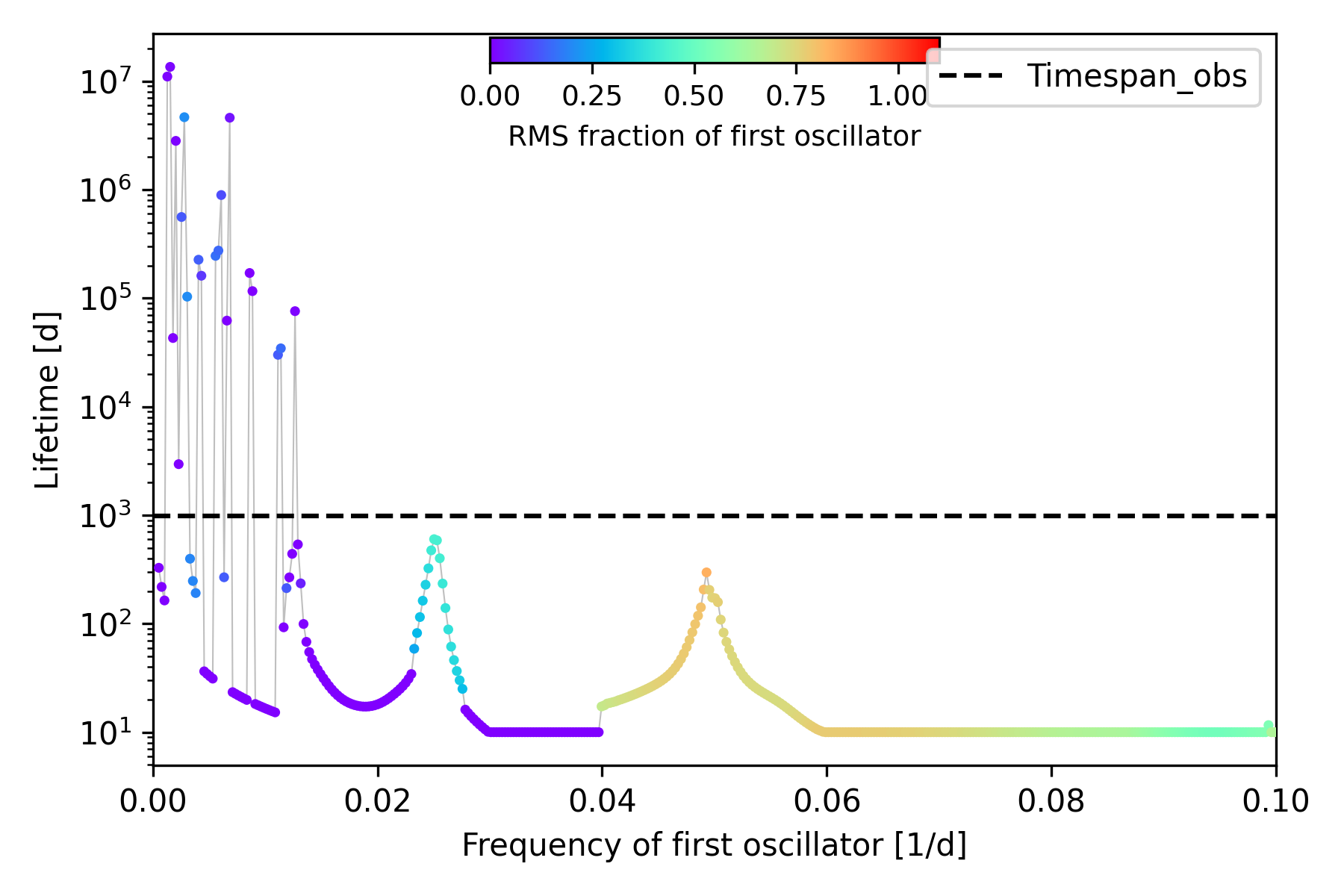}
\caption{The top plot shows the GLS periodogram of the uniform randomly sampled stellar activity data with a rotational period of 40 days. The plot is zoomed in closer to the main peak at 0.025 d$^{-1}$. The plots in the middle and bottom show the GP periodogram and the lifetime of the same data.}  
 \label{fig:uniform_random_activity}
\end{figure}

Before presenting the statistical results of our MC simulations, we show one of the simulated time series. Figure \ref{fig:activity_signal_GP_GLS_fit} shows 
RV data from a simulation of stellar activity from a TWO-asymmetric spot region configuration with a rotational period of 40 days (0.025\,d$^{-1}$). The time series exhibits a phase change at half the observation timespan, and the RMS of the data is 2.3\,m\,s$^{-1}$. It is one of the most complicated and common cases in which GLS fails to identify the activity signal. Figure \ref{fig:uniform_random_activity} shows the GLS and GP periodograms for this data. In GLS, the highest peak has $\Delta\ln L=11.0$ at a frequency of 0.050\,d$^{-1}$, which is the second harmonic of the injected signal. There is also a smaller peak of $\Delta\ln L=9.1$ (above the noise) at 0.025\,d$^{-1}$. Both peaks are below the $\Delta\ln L=15.0$, which we consider for successful detection. 

In the GP periodogram, however, the highest peak has $\Delta\ln L=21.2$ at a frequency of 0.025 d$^{-1}$, right at the true rotational frequency. There is also a smaller peak of $\Delta\ln L=15.1$ at 0.050 d$^{-1}$, which is the second harmonic signal. It is taller than its counterpart in the GLS periodogram. 
When we plot the GP periodogram at 0.025 d$^{-1}$ (the actual rotational frequency), the first oscillator has a frequency of 0.025 d$^{-1}$, and the second has a frequency of 0.050 d$^{-1}$. The RMS fraction of the first oscillator is 0.43, and that of the second oscillator is 0.76. The increase in $\Delta\ln L$ relative to the GLS periodogram at the correct frequency is due to flexible amplitudes of GP oscillators within the time series, GP's ability to change phase, and the addition of $\Delta\ln L$ from the two oscillators. It takes the GLS signal of $\Delta\ln L=11.0$ to a GP signal of $\Delta\ln L=21.2$. The higher $\Delta\ln L$ in the GP periodogram renders the activity signal a clear detection, whereas it would have been considered only a tentative detection in GLS. 
This is despite the GP periodogram being conservative in this $\Delta\ln L$ range, which yields $\Delta\ln L$ values at least 2 lower than those from the GLS periodogram. This makes the detection even more significant.

The lifetime graph at the bottom of Fig. \ref{fig:uniform_random_activity} for the stellar activity case has peaks at the rotational period and its second harmonic. 
At 0.025\,$d^{-1}$, the lifetime of the signal is 611 days. This is significant compared to the oscillators' periods but not longer than the observation timespan, which is marked by a black horizontal dashed line. 
When the first oscillator is at the rotational period, the best-fit quality factors of the two oscillators are 48 and 96, and their RV amplitudes are 1.4 m\,s$^{-1}$ and 2.5 m\,s$^{-1}$, respectively. These amplitudes can be thought of as equivalent semi-amplitudes of the activity signals of that frequency, similar to the semi-amplitude of a planetary signal. These are significant numbers compared to the RMS of the data (2.3 m\,s$^{-1}$) and more than the uncertainty of $\sim$ 1 m\,s$^{-1}$. 

At the second harmonic, 0.050\,d$^{-1}$, the first oscillator carries most of the fitted RMS (fraction 0.81, against 0.21 for the second oscillator), so this peak is not purple and is a genuine harmonic component rather than a duplicate. In contrast, the peak near 0.0125\,d$^{-1}$ (80\,d, twice the rotational period) is purple and not significant, because its first oscillator has a near-zero amplitude and the signal at the rotation frequency is modeled by the second oscillator.

\begin{figure*}
    \centering
    \includegraphics[width=1\linewidth]{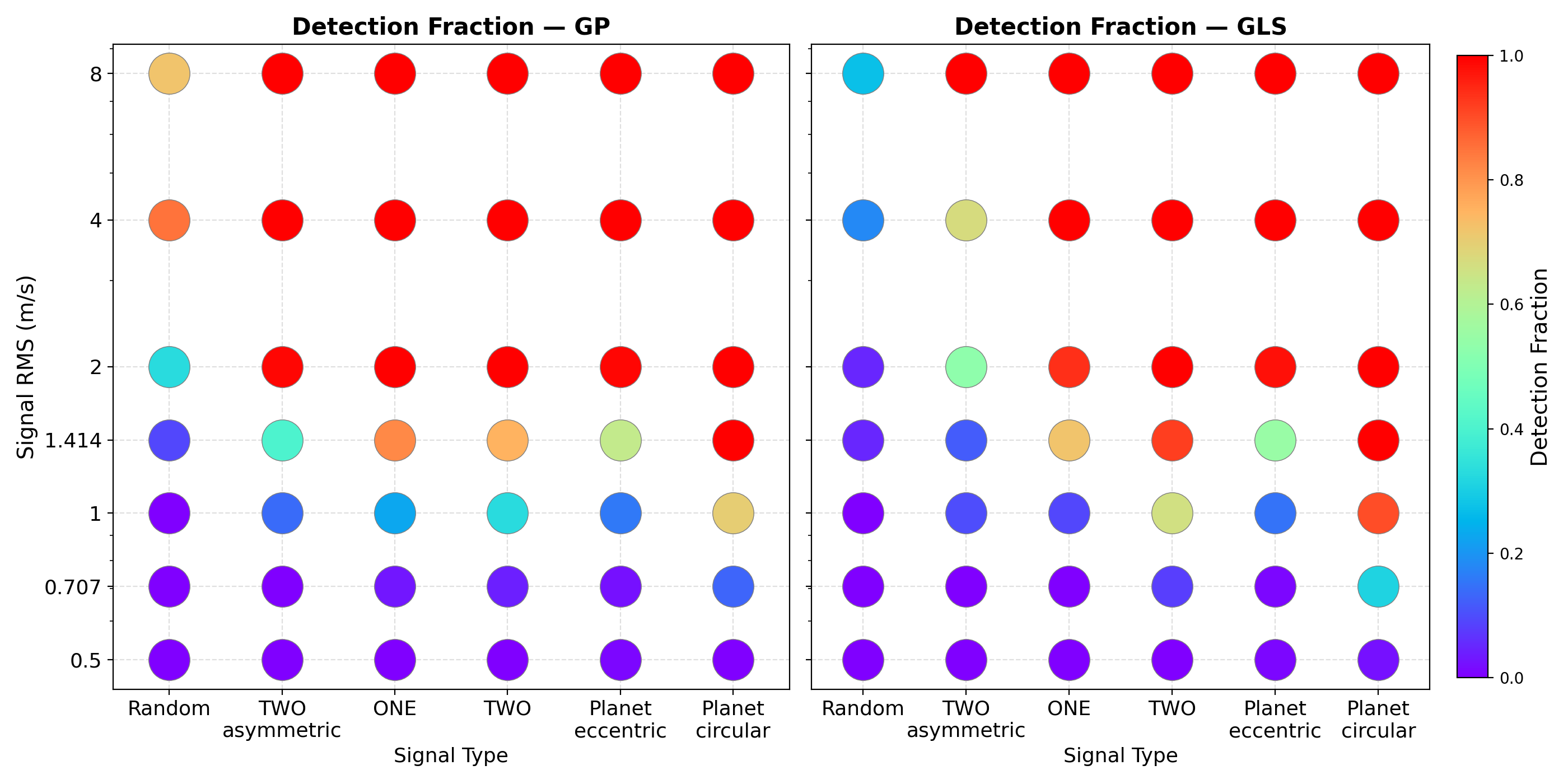} 

    \caption{Detection fraction in simulated RV data, using a common $\Delta\ln L$ = 15 detection threshold (Sect. \ref{subsec:Monte-Carlo_simulation}) for both GP and GLS periodograms. The left panel shows the detection fraction using the GP periodogram, and the right panel shows the detection fraction using the GLS periodogram. The detection fraction is color-coded, with red representing 1 and purple representing 0. The x-axis indicates the signal type: stellar activity with Random, TWO-asymmetric, ONE, and TWO spot-region configurations, and circular and eccentric Keplerian orbits. The y-axis shows the RMS of the injected signal.} 
    \label{fig:detection_fraction}
\end{figure*}

Having established the behavior of GP and GLS periodograms for planetary- and activity-induced signals, we compare the signal-detection capabilities of the two methods. Figure \ref{fig:detection_fraction} shows the detection fraction in simulated RV data for the different simulated cases and the different RMS of the injected signal. 
The detection fraction is also tabulated in Table \ref{tab:detection_probability_table} as a percentage. 
It can be seen that detecting a circular planetary signal, which is the same as a sinusoidal wave, is easy for both the GLS and the GP periodogram, with a 100\% success rate at a signal RMS as low as $\sqrt{2}$ m\,s$^{-1}$. Then the success rate declines with decreasing signal RMS, at a faster rate for the GP periodogram than for the GLS periodogram. This is because the GP periodogram shows a lower peak $\Delta\ln L$ compared to GLS for a sinusoidal signal, as shown in Fig. \ref{fig:gp_vs_gls_dlnL}. The eccentric planetary case is more difficult to detect with the GLS periodogram because its shape is not sinusoidal in time series data. For the eccentricity of 0.8, the star's velocity changes rapidly only during a short period (periastron passage) and is relatively flat the rest of the time. If the limited data points fail to capture this specific periastron passage, the signal can be missed. Eccentric planetary signals have a main peak at the orbital period and a smaller peak at half the orbital period in a GLS periodogram. The GP periodogram considers the contribution from this smaller peak. Since the planetary signal is stable, the signal has a very long lifetime, and its amplitude depends on the eccentricity and the argument of periastron. For both periodograms, the success rate of detection falls below 100\% at an RMS of $2$ m\,s$^{-1}$, but the GP periodogram slightly outperforms the GLS periodogram in the 1--2 m\,s$^{-1}$ range.

Activity simulation with the ONE spot region configuration produces a sine wave when the spot region is visible and a flat line when it is behind the star in RV. Therefore, the dSHO kernel can mimic this behavior better than a sinusoid, and hence the GP periodogram identifies the signal with 100\% success rate down to RMS $=2$ m\,s$^{-1}$, whereas GLS can only do it for signal RMS of 4 m\,s$^{-1}$ or higher. For the TWO spot-region configuration, both periodograms drop below a 100\% detection fraction at RMS $=\sqrt{2}$\,m\,s$^{-1}$, with a steeper decline for the GP periodogram. Because the two spot regions are symmetrical and on diagonally opposite sides of each other, the configuration produces an RV time series similar to a sine wave with a period half that of the rotational period of the star. The TWO-asymmetric spot region configurations produce RV in the form of a sine wave with different amplitudes depending upon which spot region is visible. There is also a phase change halfway in the time series as shown in Fig. \ref{fig:activity_signal_GP_GLS_fit}. This kind of behavior can be closely reproduced by the dSHO GP kernel, which fits the data well and makes it easier to detect with a GP periodogram. The GLS periodogram, on the other hand, yields a worse fit. The GP periodogram shows a 100\% success rate down to RMS $=2$\,m\,s$^{-1}$ while the GLS periodogram only reaches a 100\% success rate at RMS $=8$\,m\,s$^{-1}$. The Random spot configuration is the most challenging case. At any given moment, there is one dominant spot region, and the other hemisphere can be considered a spot region of smaller amplitude. But these regions change rapidly as spots appear, grow, and disappear, forming new dominant regions while others vanish. Thus, it behaves similarly to the TWO-asymmetric spot region configuration, except that the amplitudes and phases of the two regions change rapidly, typically near the average spot lifetime. Despite this complication, the GP periodogram can fit it better than GLS. At an injected signal RMS of 8\,m\,s$^{-1}$, the GP and GLS periodograms could identify the signal with 82\% and 25\% success rates, respectively. The GP periodogram only falls below the 50\% success rate at an injected signal RMS of 2\,m\,s$^{-1}$, in which case the GLS periodogram shows a success rate of 5\%.

Thus, in complex spot configurations such as TWO-asymmetric and Random active-region, the signal RMS necessary to reach a similar detection rate is approximately four times lower for the GP periodogram than for the GLS periodogram.
Importantly, this comparison assumes a uniform detection threshold of $\Delta\ln L$ for both methods. Because the GP periodogram exhibits an empirical FAP threshold roughly two units lower than that of the GLS as shown in Fig. \ref{fig:gp_gls_FAP}, imposing equal $\Delta\ln L$ thresholds penalizes the GP method relative to its true statistical significance. 
Also, for stellar activity with the ONE, TWO, TWO-asymmetric, and Random spot-region configuration, the GP periodogram shows the highest peak at the rotational period, whereas for most of these cases, the GLS periodogram shows the highest peak at its second harmonic (see Table \ref{tab:detection_probability_table}). 
Whether the GP periodogram can also differentiate periodic from quasi-periodic signals is assessed in Appendix~\ref{appC:amplitude_vs_lifetime}.

\section{Real data: GJ 880} 
\label{subsec:real_data_gj880_main}

\subsection{Data and downsampling} 
\label{subsec:real_data_gj880}

GJ\,880 is an M1.5V star at a distance of 6.87\,pc in the constellation of Pegasus \citep{Koen2010_gj880, Gaia2023_dr3}. It is one of the CARMENES RV standard stars, with a known rotational period of $39.5\,\pm\,0.2$ days and no detected exoplanets \citep{Ribas2023_planet_occurance_activity_RV, shan2024rotational_periods}. We chose this star because of its low activity ($\log \overline{R^\prime_{HK}} = -4.651\,\pm\,0.013$, \citet{Perdelwitz2021_rhk}) and because it has enough observations for downsampling studies. 

We took the last 300 CARMENES-VIS RV observations of GJ 880 (J22565+165) from Data release 1 \citep{Ribas2023_planet_occurance_activity_RV} \footnote{ CARMENES DR1: \url{http://carmenes.cab.inta-csic.es/gto/jsp/dr1Public.jsp}}. The RMS of the data is 3.5 m\,s$^{-1}$ with a median uncertainty of 1.5 m\,s$^{-1}$ and a GLS peak around 39.4 days with $\Delta\ln L$ of $\sim44$ and a peak of $\sim20$ at the harmonic period. To determine the fraction of times the GLS and the GP periodograms correctly and significantly detected the signal with a lower number of observations ($N$), we randomly downsampled the time series to $N \in \{10, 20, 30, 45, 60, 75, 100, 140,200\}$, 1000 times for each $N$, and calculated GP and GLS periodograms. The detection fraction was determined using the same criteria as in Sect. \ref{subsec:Monte-Carlo_simulation}. 

\subsection{Results} 
\label{subsec:real_data_gj880_results}

\begin{figure}
    \centering
    \includegraphics[width=1\linewidth]{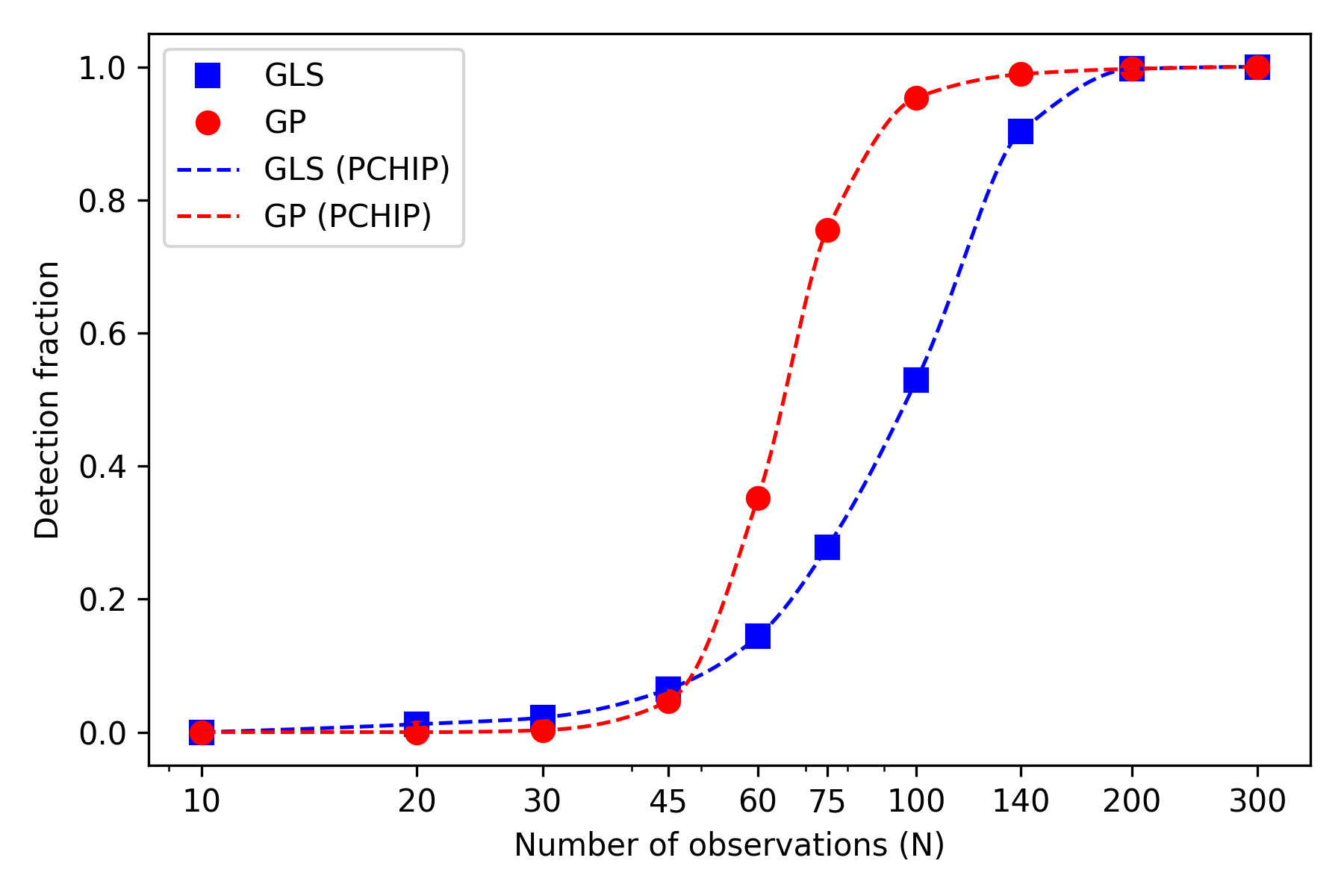}
    \caption{Detection fraction for downsampled data of GJ 880 using GLS (blue square) and GP (red circle) periodograms. PCHIP interpolation is shown in dashed lines.}
\label{fig:gj880_detection_fraction}
\end{figure}

Figure \ref{fig:gj880_detection_fraction} shows the detection fraction using GP and GLS periodograms for downsampled CARMENES RVs of GJ 880. Piecewise Cubic Hermite Interpolating Polynomial (PCHIP) interpolation of the results shows that the GLS periodogram requires around 159 observations to reach a near 0.95 detection fraction, whereas the GP periodogram requires close to 98 observations. It is a 38\% reduction in the required number of observations. Similarly, achieving a $0.50$ detection fraction requires $97$ observations with GLS versus $65$ with GP, corresponding to $\sim33\%$ fewer observations. This shows higher detection fractions for the GP periodogram than for GLS for GJ\,880, particularly in the range $50<N<100$, in which exoplanet RV surveys typically assess the nature of a candidate signal.

\section{Open-source code} \label{sec:code}
The code for the GP periodogram is made public with this paper on GitHub\footnote{\url{https://github.com/mangeshdaspute/Gaussian-Process-Periodogram/tree/main}}. It uses \textit{Celerite} \citep{ForemanMackey_2017_gp} version 0.4.3 to build a dSHO kernel and the L-BFGS-B optimizer. The GP kernel evaluations run in parallel across all CPU cores by default, using \textit{Joblib} \citep{joblib_developers_2025_15496554}. On an Apple M4 processor (10 cores), the GP periodogram is four times slower than the GLS periodogram\footnote{ \url{https://github.com/mzechmeister/GLS/tree/master/python}} \citep{Zechmeister2009GLS} and needs 2 seconds for each MC simulation with 100 observations spanning 1000 days. For each MC simulation, the grid search over initial parameters took about an additional 12 seconds per simulated dataset. 
The code outputs graphs along with a CSV file containing the results, logging optimal $\Delta\ln L$, quality factors, common lifetime, jitter, oscillator amplitudes, and RMS fractions for every frequency in the GP periodogram.

In this work, the GP periodogram uses a dSHO kernel for RV time series because the activity signal often has power at the second harmonic (Sect.~\ref{sec:method}). For time series without a harmonic component but with amplitude and phase changes, the code also implements a single SHO kernel as a separate model. It has no second oscillator and therefore no duplicate peaks at half the frequency of a signal, and it runs about twice as fast, with a ten times faster grid search over initial parameters. However, like GLS, it often shows its highest $\Delta\ln L$ peak at the second harmonic rather than at the rotational period. The GP periodogram can also be built on any other quasi-periodic GP kernel for a specific use case. 
 

\section{Discussion} \label{sec:Discussion}
In this section, we contextualize the utility and theoretical framing of the GP periodogram. 
In GLS analysis, to assess signal stability, it is customary to split the data into seasons and analyze them separately \citep{Zechmeister2019teegarden}. However, splitting the data requires enough observations in each season for a reliable periodogram, which is often not the case for sparsely sampled data. The GP periodogram accounts for phase and amplitude changes, obviating the need to split the data into seasons. In practice, if super-Nyquist frequency analysis is not required, multiple observations from an epoch should be averaged, and the observation uncertainty should not be very low ($< 0.1 \%$ of the time series RMS). Otherwise, the optimizer might fail to factorize the covariance matrix and fail to calculate the GP periodogram. We thus recommend normalizing the data to unit RMS prior to applying the GP periodogram.

The GP periodogram with the dSHO kernel shows spurious subharmonic peaks, similar to the PDC periodogram \citep{ Zucker2015_pdc1_subharmonic}. These peaks are easily identified by the near-zero RMS fraction of the first oscillator, which gives them a purple color in the periodogram and lifetime graph. 
Although we have not made a direct comparison here, for various periodic signals, such as Keplerian signals with high eccentricity, the GP periodogram may perform between the GLS and PDC periodograms, since it can model different time-series shapes. However, for eccentric Keplerian signals, Fig. \ref{fig:detection_fraction} shows no strong advantage of the GP over GLS, whereas PDC periodograms may be more sensitive. The PDC periodogram is likely better suited for detecting non-differentiable shapes with sharp changes in time series, such as sawtooth and pulse waves. For signals such as rotationally modulated stellar activity, which exhibit amplitude and phase changes along with power in the second harmonic, the GP periodogram may outperform it. 
Peak power in partial USuRPER and partial PDC periodograms decreases when phase and amplitude changes occur in the time series data, which is commonly observed in quasi-periodic signals such as stellar activity. The GP kernel accommodates such changes through its finite lifetime, but we have not compared the sensitivity of the GP periodogram with these methods. 

The $\ell_1$-periodogram does not provide a post-detection classification \citep{Hara2017_l1_periodogram}, and kernel smoothing tracks modulation without classifying the signal \citep{Suveges2018_kernel_smoothing}. The apodized sine periodogram tests strict periodicity \citep{Hara2022_apodised_sine}. The Keplerian and apodized Keplerian periodograms address signal coherence, but remain shape-constrained to Keplerian orbits and do not natively accommodate harmonic power \citep{Gregory2016_apodised_keplerian}. Our empirical results suggest that the GP periodogram combines these capabilities into a single, self-consistent statistical framework for detecting stellar activity signals. The GP periodogram required approximately four times lower signal RMS to match GLS’s detection fraction for complex spot configurations and required $\sim38\%$ fewer observations to reach a 0.95 detection fraction in our one real-data test case of Sect. \ref{subsec:real_data_gj880_results}. At moderate computational cost, these results suggest that the GP periodogram can serve as a first-pass exploratory tool for stellar activity signals, with higher detection fractions than GLS in our simulations of complex spot configurations and in one real star (GJ 880). Whether this holds for a broader sample of stars, and how it compares with the $\ell_1$-periodogram, kernel smoothing, and the Keplerian and apodized Keplerian periodograms, remains to be tested. 


As with other periodograms, the GP periodogram can also be applied to activity indicator time series that are not expected to contain a planetary signal, making it easier to find the rotational period \citep{schofer2019_activity_indicators_rotational_period, schofer2022_rotational_variations_activity_indicators, Kemmer2025_cluster}. Differential photometry of stars is often used to determine their rotational periods, and it provides a larger number of observations over multiple years \citep{McQuillan2013_harmonic, Newton2016_rotational_period_habitability, shan2024rotational_periods, Giacobbe2020_photometry_rotation_period, Irwin_2011_photometry_rotation_period}. Therefore, the GP periodogram can be effective at identifying the rotational periods of stars from these data. \citet{Angus2018_GP_rotational_periods} address a similar problem with a quasi-periodic GP and infer a posterior distribution for the rotation period by MCMC. On 333 simulated  Kepler-like light curves, their GP recovers periods more accurately than both an autocorrelation function and a sine-fitting Lomb-Scargle periodogram. While their approach estimates the period and its uncertainty, the GP periodogram tests whether a signal is present by using $\Delta\ln L$, calibrated to measure false-alarm probability, and separates periodic from quasi-periodic signals using the kernel lifetimes and amplitudes. Since the two methods have not been tested on the same data, a direct comparison of period accuracy and uncertainty calibration is left for future work.

Our Monte Carlo simulations (Sect. \ref{subsec:Monte-Carlo_simulation_main}) use a single, fixed configuration: a spot lifetime of 200 days, a rotation period of 40 days, an observation timespan of 1000 days, and 100 randomly sampled observations. This is a typical, but not unique, scenario for ground-based RV monitoring of a slowly rotating star. We did not test how the results depend on these choices. We expect the GP periodogram’s advantage over GLS to depend on the spot lifetime relative to the rotation period. A shorter lifetime should produce faster amplitude and phase changes, and thus a more strongly quasi-periodic signal, which should favor the GP periodogram’s flexible covariance model over the fixed-shape GLS sinusoid. A lifetime much longer than the observation timespan should instead produce a near-stable sinusoid, for which the GP periodogram offers little advantage. Testing this dependence quantitatively, over a grid of spot lifetimes, is left for future work. We encourage readers to explore other timespans, cadences, and spot lifetimes using the public code (Sect. \ref{sec:code}). 

The GP periodogram has room for improvement. The nonzero floor could be removed with an alternative null model. A null model in the form of a dSHO kernel, similar to the GP periodogram kernel at a given frequency but with quality factors of 0.5, does get rid of the nonzero floor, but it also reduces the peak $\Delta\ln L$, and it is not physically intuitive. The grid search over initial parameters is currently a limiting factor for execution speed. A better optimizer that avoids getting stuck in local minima, or a better guess for the initial parameter values based on data properties like RMS and the observation timespan, would be ideal.

A multivariate GP may increase the $\Delta\ln L$ difference between the noise and the signal and improve signal detection by adding information from multiple related time series, such as the RV time series of the individual echelle orders \citep[the RVO matrix;][]{Zechmeister2018_serval_crx}. 
Since different orders are affected differently by stellar activity, the Doppler shift they induce is not coherent across orders (i.e., chromatic), so the amplitudes should differ between orders. A multivariate GP can therefore share one lifetime across all orders, with the two oscillators of the dSHO kernel, while fitting the amplitude of each order independently. 
A multivariate Gaussian process can also be applied to multiple activity-indicator time series simultaneously to estimate the rotational period. In either case, high computational costs and susceptibility to local minima limit the utility of this approach. 

The GP periodogram in its current form with a univariate Gaussian process and dSHO kernel is effective. Once a signal is identified in an RV time series with an observation timespan of more than 10 times the period of the candidate signal, a color other than purple would indicate that it is not a duplicate. The significance of the signal can be estimated from the FAP values presented in Fig.\,\ref{fig:gp_gls_FAP}, while the nature of the signal can be determined from the best-fit lifetimes and amplitudes of both oscillators. The following points, inferred from Fig. \ref{fig:amplitude_vs_lifetime}, may serve as example qualitative guidelines:
\begin{enumerate}
    \item If the common lifetime of the oscillators is more than 10 times the timespan of observations, with a significant RMS fraction of the first oscillator compared with the data RMS, then it is likely a periodic (planetary) signal. If the amplitude of the second oscillator is lower than the typical uncertainty, then it is probably a circular planet. If the amplitude of the second oscillator is more than the typical uncertainty, then it is more likely an eccentric planet. 
    \item If the amplitudes of both oscillators are higher than typical uncertainty of the data, and lifetimes are lower than 10 times the timespan of observation, and more than the minimum lifetime possible for the period, then it is likely an activity signal (quasi-periodic). Amplitude and phase changes lead to lifetimes shorter than the observation timespan.
    \item Amplitude of the first oscillator is usually less than that of the second oscillator for an activity signal, while it is the other way around for a planetary case.
\end{enumerate}

\section{Conclusions} \label{sec:Conclusion}
We have presented the GP periodogram with a dSHO kernel as a new tool for detecting periodic and quasi-periodic signals in time series. We also compared its performance with the GLS periodogram for the common cases of detecting planet-induced and stellar-activity-induced signals in RV time series. Even though the GP periodogram is slightly more complicated and slower than the GLS periodogram, it is also capable of detecting quasi-periodic signals at lower S/N and distinguishing them from periodic signals, making it more informative about the nature of the signal. The key features of the GP periodogram with a dSHO kernel are:
\begin{enumerate}
    \item It can identify periodic signals, such as Keplerian orbits, in radial velocity data;
    \item  It achieves higher detection fractions than the GLS periodogram for Random and TWO-asymmetric spot-region configurations, even in the presence of evolving spots, power at the second harmonic, amplitude and phase variations, where it can correctly identify the rotational period with S/N values four times smaller than what is needed for the GLS periodogram; 
    \item It gets higher $\Delta\ln L$ at the rotational period instead of the second harmonic more often than the GLS periodogram;
    \item It can differentiate between periodic and quasi-periodic signals, like Keplerian and stellar activity signals, using the lifetimes and the amplitudes of the terms of the GP kernel;
    \item On downsampled CARMENES radial velocity data of GJ 880, which serves as a test case of a low-activity star with a known rotation period, it reaches a 0.95 detection fraction with about 38\% fewer observations than the GLS periodogram, suggesting higher sensitivity; and
    \item It is computationally efficient, owing to the fast Celerite implementation of the SHO kernel and to parallel execution, and it is publicly available on GitHub\footnote{ \url{https://github.com/mangeshdaspute/Gaussian-Process-Periodogram/tree/main}}.
\end{enumerate}




We emphasize that the GP periodogram complements the GLS periodogram rather than replacing it. GLS detects clean, circular Keplerian signals at lower amplitudes, whereas the advantage of the GP periodogram is specific to signals whose amplitude and phase change over time, such as rotationally modulated activity. We therefore recommend using both. Since stellar activity has kept the detected semi-amplitudes near the m\,s$^{-1}$ level even as RV precision has improved below it, identifying rotational signals and distinguishing them from Keplerian ones remains essential. The GP periodogram offers a statistically grounded and interpretable approach to identifying stellar rotation periods in noisy, sparsely sampled data, which can aid exoplanet detection.



\begin{acknowledgements}
We thank Shay Zucker and Mathias Zechmeister for their helpful insights and comments about the paper. This research was partially supported by the Israel Science Foundation through grant No. 1404/22. M.D. thanks AGASS and Ariel University for funding and facilitating the research visits to TIFR and ICE, and expresses his gratitude to both host institutions for their generous hospitality. I.R. and M.P. gratefully acknowledge support from Spanish grants PID2021-125627OB-C31, PID2023-150491NB-I00 and PID2024-158486OB-C31 funded by MCIU/AEI/10.13039/501100011033 and by “ERDF A way of making Europe”,  from the programme Unidad de Excelencia María de Maeztu CEX2020-001058-M financed by MCIN/AEI/10.13039/501100011033 and by the MaX-CSIC Excellence Award MaX4-SOMMA-ICE, from the Generalitat de Catalunya/CERCA programme, and from the European Research Council (ERC) under the European Union’s Horizon Europe programme (ERC Advanced Grant SPOTLESS; no. 101140786). 
\end{acknowledgements}

\bibliography{bibliography} 
\bibliographystyle{aa}

\begin{appendix}
\nolinenumbers

\section{Detection probability: GP vs GLS}\label{appB:MC Simulations Results Table}

Table \ref{tab:detection_probability_table} shows the results of our MC simulations estimating the detection probability of the GP vs the GLS periodogram for different signal types across varying signal RMS. Table \ref{tab:detection_probability_table} reports the same detection fraction defined in Sect. 7.1, expressed as a percentage.

\begin{table*}
    \caption{Detection probability: GP vs GLS for different signal types across varying Signal RMS.}
    \label{tab:detection_probability_table}
    \centering
    \begin{tabular}{cccccccc}
        \hline
        & \multicolumn{5}{c}{Signal Type} \\
        \hline
        Signal RMS [m\,s$^{-1}$] & Random & TWO-asymmetric & ONE & TWO & Eccentric planet & Circular planet \\
        \hline
        8            & 82 | 25  & 100 | 100 & 100 | 100  & 100 | 100 & 100 | 100  & 100 | 100 \\
                     & (66 | 1) &(100 | 1)  & (100 | 6)  & (85 | 0)  & (100 | 100)& (100 | 100)\\ 
                     \\ 
        4            & 85 | 18  & 100 | 67  & 100 | 100  & 100 | 100 & 100 | 100  & 100 | 100 \\
                     & (82 | 0) & (100 | 5) & (100 | 38) & (75 | 0)  & (100 | 100)& (100 | 100)\\
                     \\
        2            & 33 | 5   & 100 | 53   & 100 | 94   & 100 | 100 & 99 | 98    &100 | 100 \\
                     & (32 | 2) & (100 | 6)  & (100 | 35) &  (61 | 0) & (99 |98)  & (100 | 100)\\ 
                     \\
        $\sqrt{2}$   & 9 | 5    & 40 | 12   & 82 | 72    & 75 | 92   & 63 | 55    & 100 | 100 \\
                     & (9 | 0)  & (39 | 0)  & (82 | 21)  & (32 | 0)  & (63 | 55)  & (100 | 100)\\
                     \\
        1            & 0 | 0    & 14 | 10   & 23 | 9     & 33 | 66   & 16 | 15    & 70 | 90  \\
                     & (0 | 0)  & (13 | 1)  & (23 | 3)   & (15 | 0)  & (16 | 14 ) & (70 | 90)\\ 
                     \\
        $1/\sqrt{2}$ & 0 | 0    & 0 | 0     & 3 | 0      & 4 | 8     & 2 | 1      & 13 | 31   \\
                     & (0 | 0)  & (0 | 0)   & (3 | 0)    & (3 | 0)   & (2 | 1)    & (13 | 31) \\
                     \\
        0.5          & 0 | 0    & 0 | 0     & 0 | 0      & 0 | 0     & 1 | 1      & 0 | 2    \\
                     & (0 | 0)  & (0 | 0)   & (0 | 0)    & (0 | 0)   & (0 | 1)    & (0 | 2)  \\
        \hline
    \end{tabular}
    \tablefoot{Values represent detection probability, in percent, for the GP (left) and GLS (right) methods, respectively. Numbers without brackets represent the success probability when considering the first two harmonics. Numbers in round brackets indicate the probability of detecting the signal at the injected period.}
\end{table*}

\section{Differentiating periodic signals from quasi-periodic signals}\label{appC:amplitude_vs_lifetime}

\begin{figure*}[t]
    \centering
    \begin{subfigure}{0.48\textwidth}
        \centering
        \textbf{Circular Planet} \\ 
        \includegraphics[width=\linewidth]{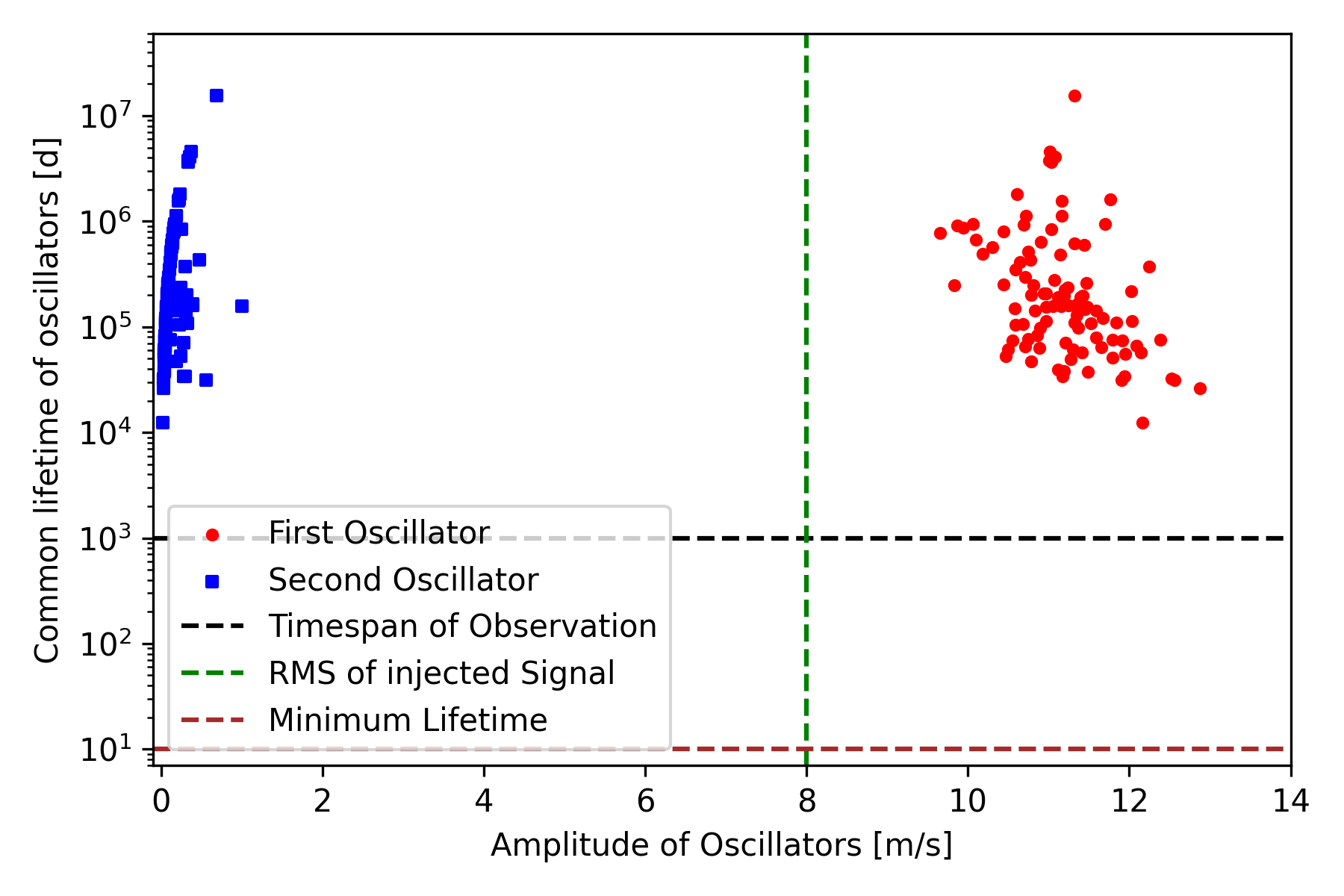}
        \label{fig:plot1}
    \end{subfigure}
    \hfill
    \begin{subfigure}{0.48\textwidth}
        \centering
        \textbf{Eccentric Planet} \\
        \includegraphics[width=\linewidth]{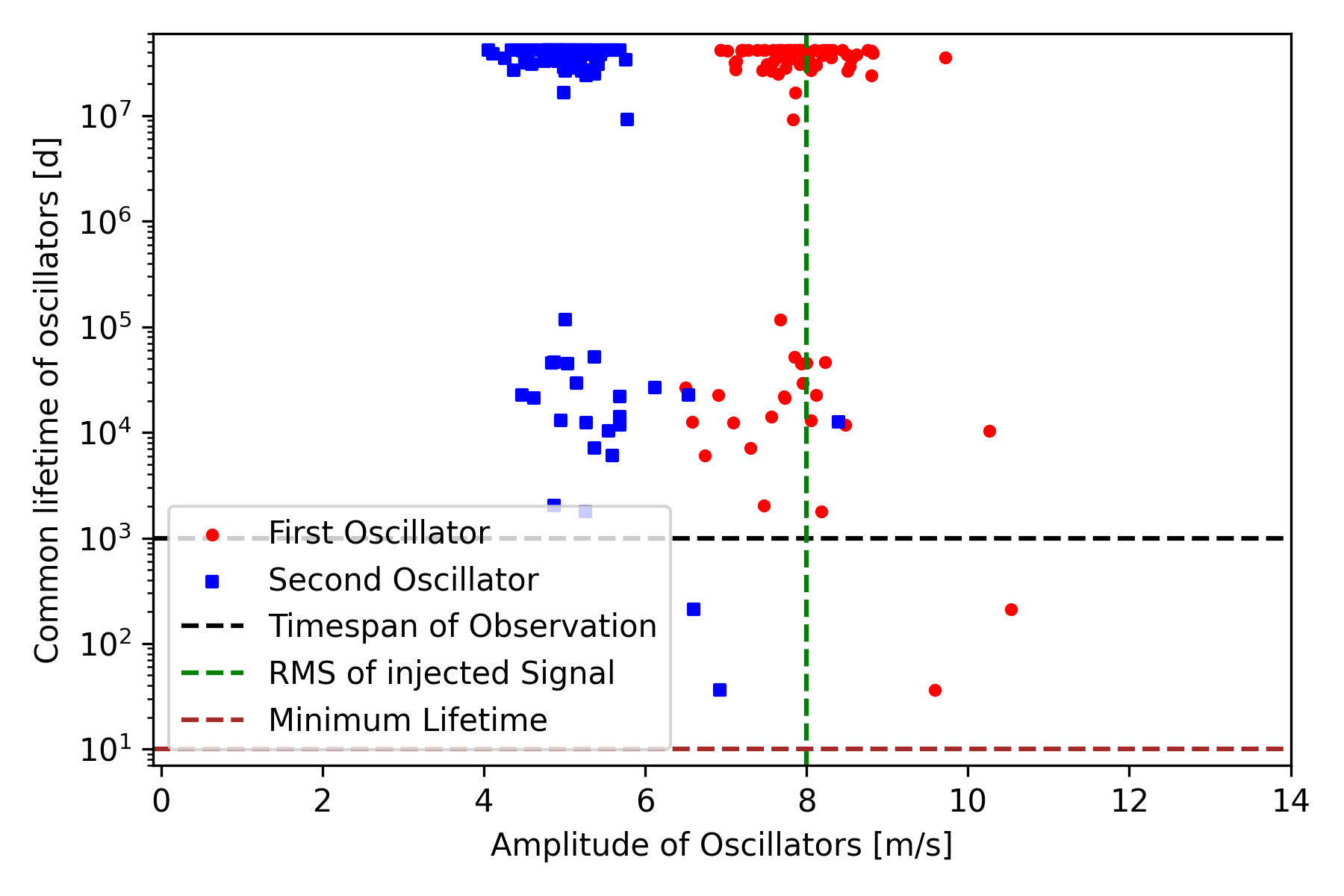}
        \label{fig:plot2}
    \end{subfigure}


    \begin{subfigure}{0.48\textwidth}
        \centering
        \textbf{ONE Spot Region} \\
        \includegraphics[width=\linewidth]{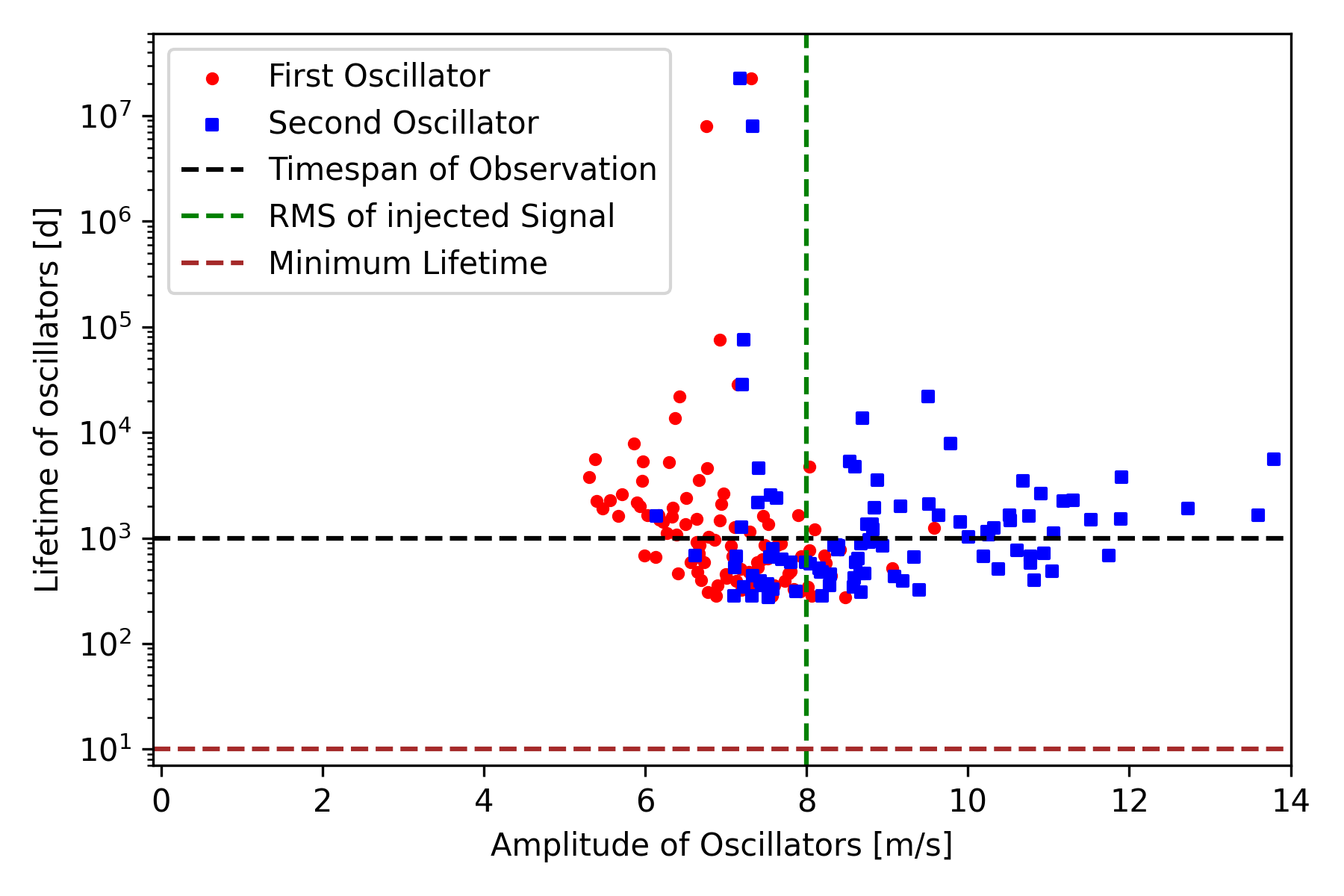}
        \label{fig:plot3}
    \end{subfigure}
    \hfill
    \begin{subfigure}{0.48\textwidth}
        \centering
        \textbf{Random} \\
        \includegraphics[width=\linewidth]{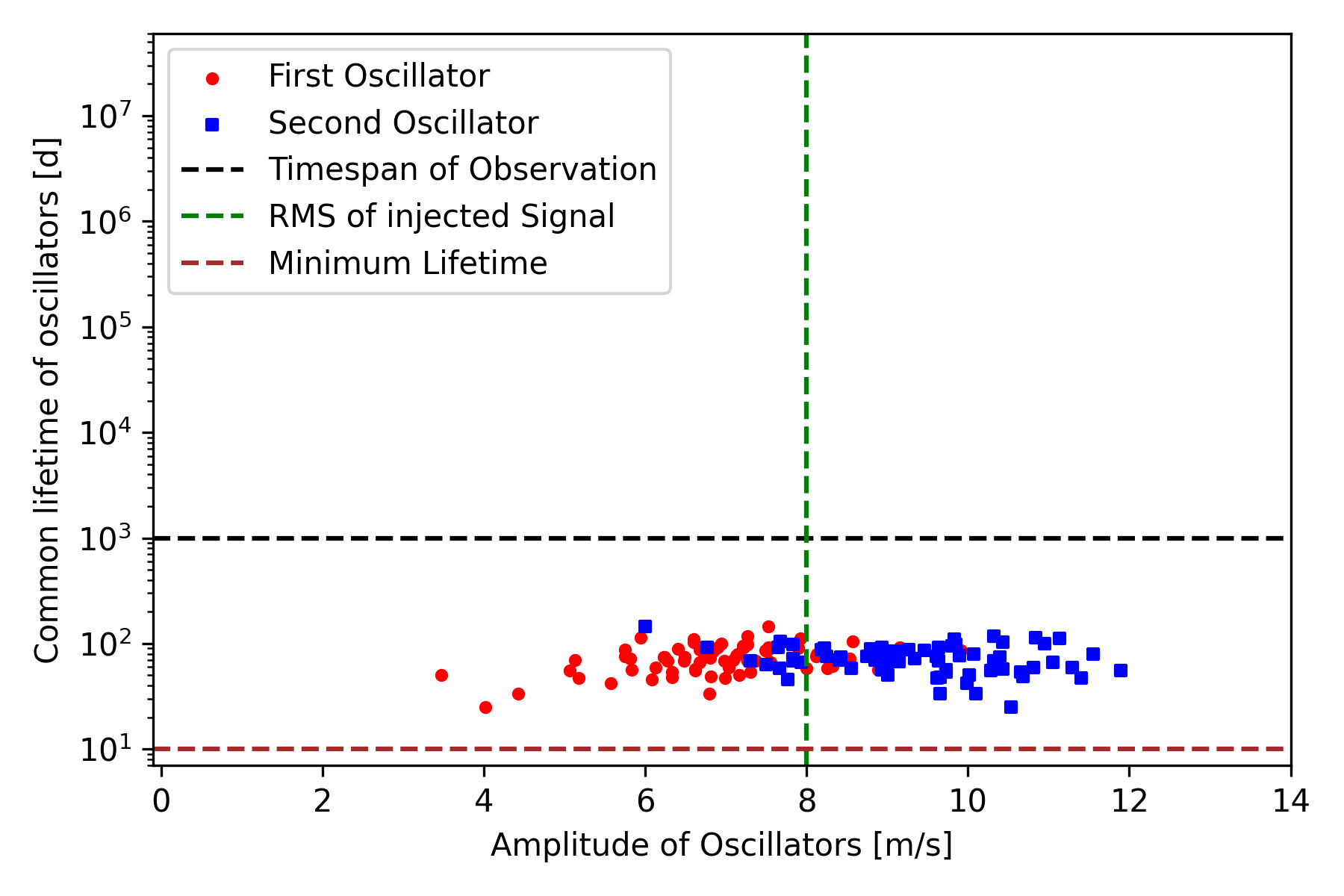}
        \label{fig:plot4}
    \end{subfigure}


    \begin{subfigure}{0.48\textwidth}
        \centering
        \textbf{TWO Spot Regions} \\
        \includegraphics[width=\linewidth]{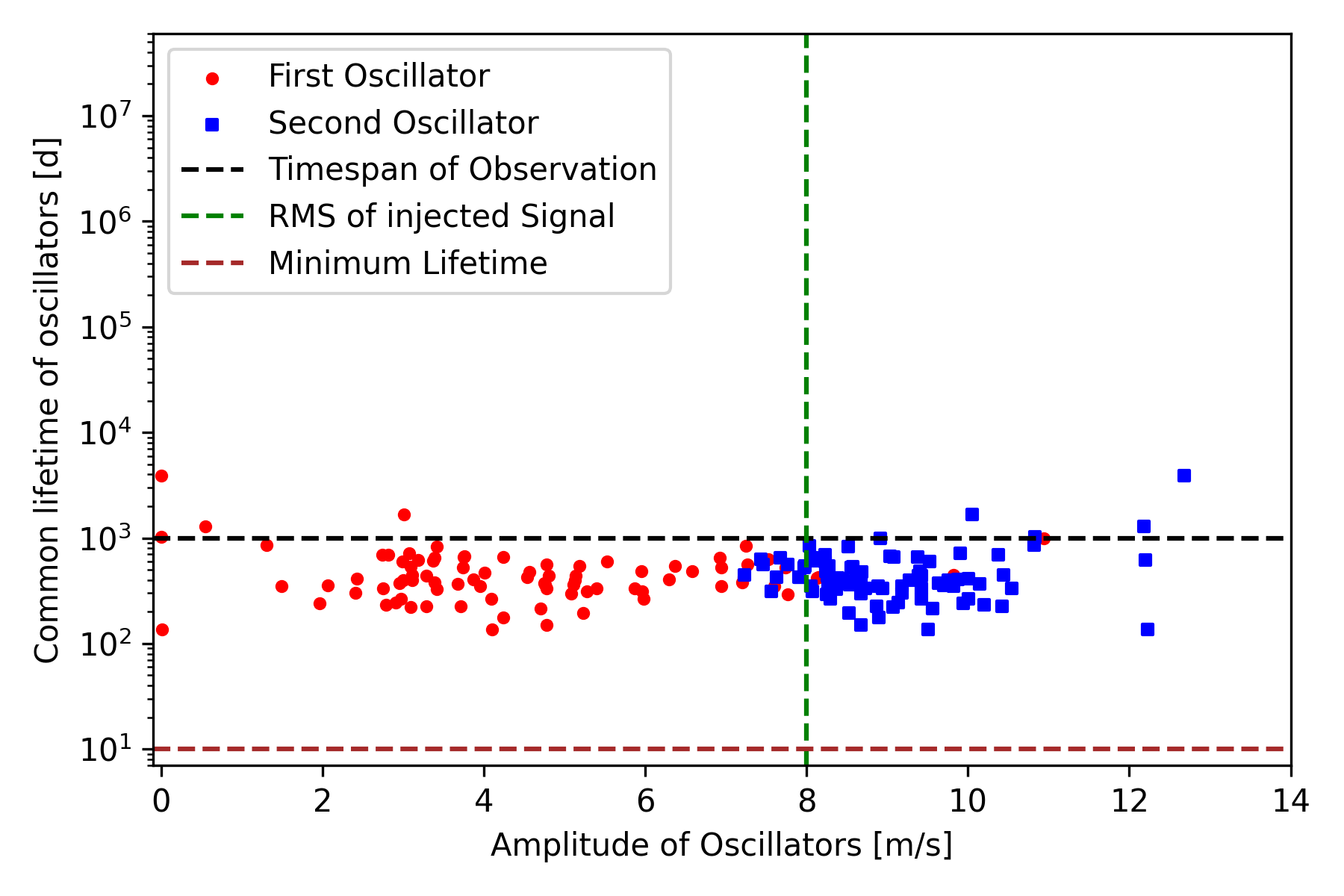}
        \label{fig:plot5}
    \end{subfigure}
    \hfill
    \begin{subfigure}{0.48\textwidth}
        \centering
        \textbf{TWO-asymmetric Spot Regions} \\
        \includegraphics[width=\linewidth]{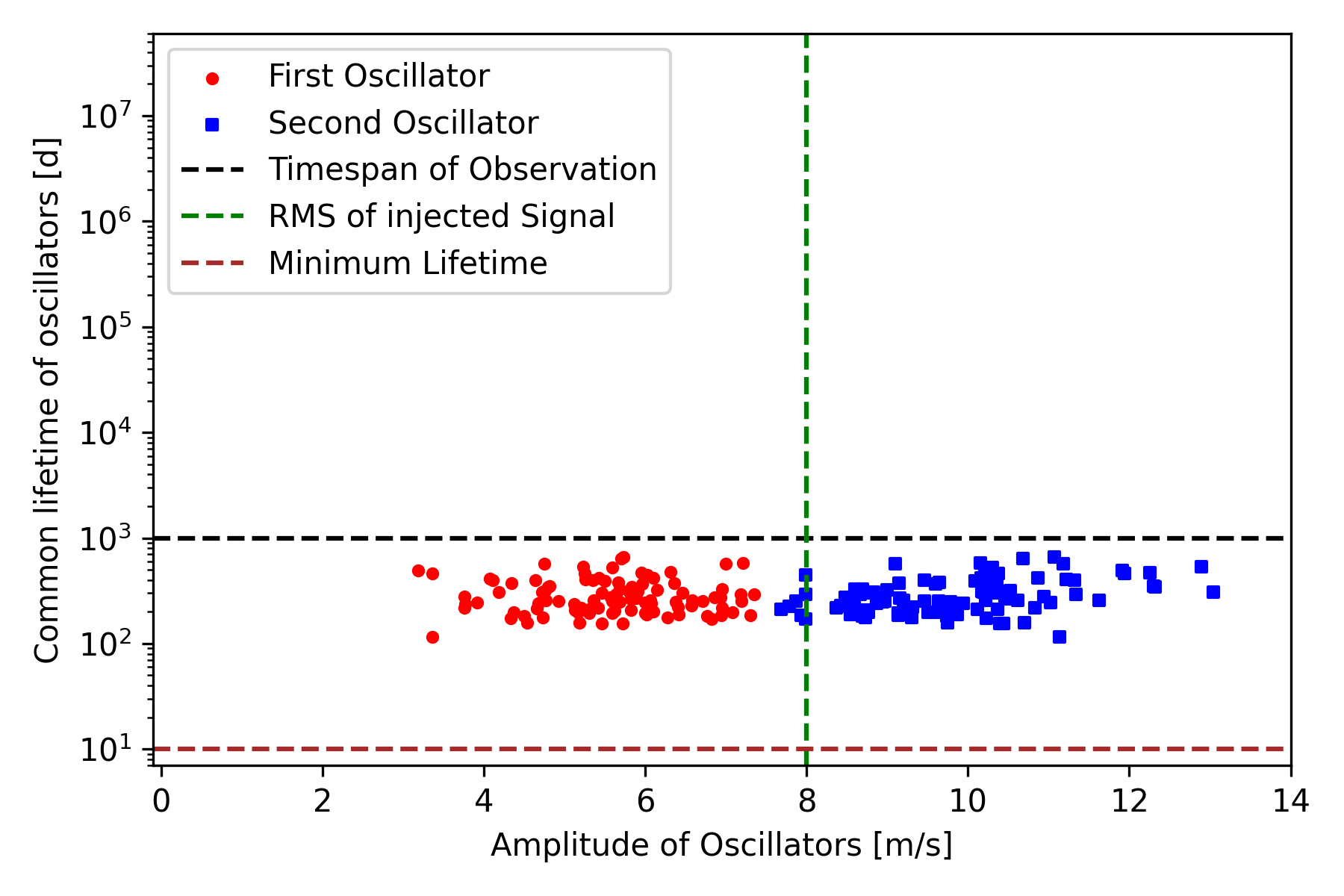}
        \label{fig:plot6}
    \end{subfigure}

    \caption{Amplitude vs lifetime of both oscillators for the highest $\Delta\ln L$ models with successful detection of signal in MC simulations. The first oscillator is in red circles, while the second oscillator is in blue squares. The RMS of the injected signal is marked in green dotted vertical line, the timespan of observations is marked in black dotted horizontal line, and the minimum lifetime possible for a 40-day simulated signal is marked in brown dotted horizontal line.}
    \label{fig:amplitude_vs_lifetime}
\end{figure*}

Once a signal is identified, and it is clear that it is not a statistical fluctuation or a duplicate, the nature of the signal, whether it is periodic or quasi-periodic, can be assessed. 
We do so by investigating the expected amplitude and lifetime values at the best-fit period. Results from the different MC simulations, with the RMS of the injected signal set to 8 m\,s$^{-1}$, are shown in the different plots of Fig. \ref{fig:amplitude_vs_lifetime} to visualize the distribution for cases where the correct frequency was identified with a high detection fraction. The maximum quality factor for the first and the second oscillators is 1.6 million and 3.2 million, respectively, because the upper bound on $\ln Q$ was set to 15. At the correct rotational or orbital period of 40 days (0.025 d$^{-1}$) in the GP periodogram, it leads to a maximum common lifetime of the oscillators of 41.6 million days. Similarly, the minimum lifetime is restricted to 10 days.  

Figure \ref{fig:amplitude_vs_lifetime} shows 
that, in the circular planetary case, the signal has a very long lifetime, exceeding 10 times the timespan of observation. The amplitude of the injected signal matches the amplitude of the first oscillator and lies close to 11.3 m\,s$^{-1}$. There is no signal at the period corresponding to the second oscillator, so the oscillator is essentially shut down by assigning it a very low amplitude (below the typical uncertainty), resulting in a very small RMS fraction of the second oscillator compared to the RMS of the data. In all 100 simulations, the signal lifetime is greater than ten times the observation timespan. 

For an eccentric planetary signal, both oscillators have significant amplitude, and the first oscillator contributes more than the second. But the signal in both oscillators is usually stable. In more than 90\% of the simulations, the best-fit lifetimes are very long, exceeding the observation timespan by more than 10 times, and the quality factors for both oscillators exceed 1000. So, for a stable, coherent in time, periodic signal, one should expect the lifetime to be at least ten times the timespan of observation. Ideally, they should go to the upper limit of their lifetime and not be related to the timespan of observation. But since a periodogram is a grid search over the oscillators' frequencies, the optimal frequency might be missed, leading to a slightly suboptimal lifetime in the simulations. The situation might be further exacerbated by the noise and uncertainty properties. 
In rare cases where the oscillators' lifetimes fall below 10 times the observation timespan, the signal might be mistaken for activity. But it should be noted that the amplitude of the first oscillator is higher. This is the second discriminator for planetary and activity signals. Unlike activity signals, usually planetary signals have a higher amplitude in the first oscillator. The amplitude of the second oscillator increases with the eccentricity of the orbit. 

The TWO spot region produces a sinusoidal signal distorted by added noise and the effects of appearing, growing, and disappearing spots. However, there is always at least one spot in each active region, and the locations of the regions do not change. Therefore the signal lifetime is close to the timespan of observation. If the timespan of observation were different, the lifetime of the oscillators would have been closer to that value. In general, the amplitudes of the second oscillator are greater than those of the first oscillator for the corresponding simulation. In the rare case where the spot-covered area remains nearly constant throughout the observation baseline, the amplitude of the first oscillator approaches zero. 

In the TWO-asymmetric spot region configuration, oscillators have a lifetime of around 200 days. 
The spot formation was paused between 400 and 500 days, and spot regions were rotated by 90$^\circ$, which led to amplitude and phase changes, resulting in lifetimes shorter than the observation timespan. 
Both oscillators have significant amplitudes compared to the RMS of the data, with the first having a smaller amplitude than the second.

The Random spot configuration exhibits rapid phase and amplitude changes in the RV time series. This is one of the more realistic MC simulations of activity compared to others, and it demonstrates an incoherent, unstable signal. The lifetimes of the oscillators are, on average, an order of magnitude smaller than the timespan of observation. It will not be limited by the timespan of observation in real data except in the case of a very short timespan of observation, of less than the average lifetime of the spots. The lifetimes in some simulations are lower than the rotational period, although significantly higher than the minimum possible value of 10 days. The amplitudes of both oscillators are significant relative to the data RMS. The amplitude of the second oscillator is generally greater than that of the first. However, in rare cases where the spot map remains nearly constant over most of the observation baseline, the first oscillator exhibits a higher amplitude. 

The ONE spot region signal can be approximated by the sum of two oscillators at the rotational frequency and twice that frequency, whose constructive and destructive interference shapes the signal like a truncated Fourier series \citep{Folland1992_truncated_fourier}. Since a GP can change amplitude, it fits better than a combination of two such sine waves. The second-harmonic oscillator shows a slightly higher amplitude than the signal at the rotational period, and both oscillators have significant amplitudes compared to the RMS of the data. The lifetime of the signal is close to the timespan of observation. In the simulation, we ensured that there was no phase change and that at least one spot was on the star's surface at any given time. This led to a more stable signal. Thus, the quality factor and lifetimes of the oscillators in this case are dependent on the timespan of observation. In real observations, lifetimes will be limited by amplitude and phase changes if the spots disappear for a while or if the spot region changes on the star's surface. If there is a phase change and spots disappear for a few rotation periods, the lifetimes will be lower than the timespan of observation, provided the timespan of observation is more than the average lifetime of the spots. If there is always at least one spot in the active region and its location does not change, then the lifetime will be closer to the observation timespan.

Figure~\ref{fig:amplitude_vs_lifetime} covers only the cases we simulated, so we use it as a guide for classifying signals found in real data. Two quantities differentiate between Keplerian and rotational signals: the lifetime of the oscillators and the amplitudes of the two oscillators.

The oscillator lifetime is an order-of-magnitude estimate of the autocorrelation time of the signal. It is not the spot lifetime (200\,d, Sect.~\ref{subsec:Monte-Carlo_simulation}). For most planetary signals it is at least ten times the timespan of observations. Beyond that value it is unconstrained and only means that the signal is coherent and stable over the whole baseline. For activity signals it is usually below ten times the timespan, especially when the amplitude and phase change.

For activity signals, the second oscillator generally has a higher amplitude than the first, and both amplitudes exceed the typical uncertainty of the data. For planetary signals, the second oscillator always has a lower amplitude than the first, even for $e=0.8$. For circular orbits it is effectively shut down, with an amplitude below typical uncertainty of the data.

In a handful of simulations, a highly eccentric planetary signal could be confused with activity, because its lifetimes were close to the timespan of observations and both oscillators had significant amplitudes. Even in these cases, the higher amplitude of the first oscillator indicated the planetary nature of the signal. 

\end{appendix}

\end{document}